\documentclass[10pt,twocolumn,showpacs,showkeys,preprintnumbers,amssymb,aps,superscriptaddress]{revtex4-2}
\usepackage{ragged2e}
\usepackage[T1]{fontenc}
\usepackage{lmodern}
\usepackage[utf8]{inputenc}
\usepackage{microtype}

\newif\ifdraft
\drafttrue
\ifdraft
  \usepackage[
    a4paper,
    left=1.5cm,
    right=1.5cm,
    top=2cm,
    bottom=2cm
  ]{geometry}
\fi
\usepackage{amsmath, amssymb, amsthm}
\usepackage{mathtools}
\usepackage{bm}
\usepackage{physics} 

\usepackage{graphicx}
\usepackage{booktabs}
\usepackage{orcidlink}

\usepackage{hyperref}
\usepackage[nameinlink,capitalise]{cleveref}

\allowdisplaybreaks
\newcommand{\fullfigwidth}{\textwidth}

\hypersetup{
  colorlinks=true,
  linkcolor=blue,
  citecolor=blue,
  urlcolor=blue,
  breaklinks=true,
  pdfinfo={
    Title={Quantum camera for imaging many-body dynamics},
    Author={Prof. Qiao Lab Collaboration},
    Subject={Quantum Physics},
    Keywords={Quantum Thermalization, Entanglement Dynamics, Many-Body Localization, Quantum Simulation}
  }
}

\crefname{equation}{Eq.}{Eqs.}
\Crefname{equation}{Equation}{Equations}
\crefname{figure}{Fig.}{Figs.}
\Crefname{figure}{Figure}{Figures}
\crefname{section}{Sec.}{Secs.}
\Crefname{section}{Section}{Sections}
\crefname{theorem}{Theorem}{Theorems}
\Crefname{theorem}{Theorem}{Theorems}

\providecommand{\Ccontrast}{\mathcal{C}}
\providecommand{\Pur}{\mathcal{P}}

\providecommand{\Id}{\mathbb{I}}

\theoremstyle{plain}
\newtheorem{theorem}{Theorem}
\newtheorem{lemma}[theorem]{Lemma}

\newtheorem{corollary}[theorem]{Corollary}

\theoremstyle{definition}

\theoremstyle{remark}

\usepackage[framemethod=default]{mdframed}

\newmdenv[
  linewidth=0.5pt,
  skipabove=6pt,
  skipbelow=6pt,
  innertopmargin=6pt,
  innerbottommargin=6pt,
  innerleftmargin=6pt,
  innerrightmargin=6pt,
]{infobox}

\newenvironment{ibox}[1]{%
  \begin{infobox}%
    \textbf{#1}\par\medskip
}{%
  \end{infobox}%
}

\makeatletter
\AtBeginDocument{\let\hyper@n@ormalise\relax}
\makeatother
\begin{document}
\title{Quantum camera for imaging many-body dynamics}

\author{Atta ur Rahman~\!\!\orcidlink{0000-0001-7058-5671}}
\affiliation{School of Physical Sciences, University of Chinese Academy of Sciences, Yuquan Road 19A, Beijing 100049, China}

\author{Ming-Xing Luo}
\email{mxluo@home.swjtu.edu.cn}
\affiliation{School of Information Science and Technology, Southwest Jiaotong University, Chengdu 610031, China}

\author{Muhammad Noman~\!\!\orcidlink{0009-0003-6136-0114}}
\affiliation{Institute of Fundamental Physics and Quantum Technology and
School of Physical Science and Technology,
Ningbo University, Ningbo 315211, China}

\author{M. Y. Abd-Rabbou~\!\!\orcidlink{0000-0003-3197-4724}}
\affiliation{School of Physical Sciences, University of Chinese Academy of Sciences, Yuquan Road 19A, Beijing 100049, China}
\affiliation{Mathematics Department, Faculty of Science, Al-Azhar University, Nassr City 11884, Cairo, Egypt}

\author{Ao-Xiang Liu~\!\!\orcidlink{0009-0006-2762-0922}}
\affiliation{School of Physical Sciences, University of Chinese Academy of Sciences, Yuquan Road 19A, Beijing 100049, China}

\author{Xue‑Hao Yu}
\affiliation{School of Physical Sciences, University of Chinese Academy of Sciences, Yuquan Road 19A, Beijing 100049, China}

\author{Saeed Haddadi~\!\!\orcidlink{0000-0002-1596-0763}}\email{haddadi@ipm.ir}
\affiliation{School of Particles and Accelerators, Institute for Research in Fundamental Sciences (IPM), P.O. Box 19395-5531, Tehran, Iran}

\author{Cong-Feng Qiao~\!\!\orcidlink{0000-0002-9174-7307}}
\email{qiaocf@ucas.ac.cn}
\affiliation{School of Physical Sciences, University of Chinese Academy of Sciences, Yuquan Road 19A, Beijing 100049, China}
\affiliation{International Centre for Theoretical Physics Asia-Pacific, UCAS, Beijing 100190, China}

\begin{abstract}
Entanglement growth accompanies information spreading in isolated quantum systems, yet direct access to many-body entanglement remains experimentally demanding. Existing approaches often require bulk-wide measurements, multiple copies, or time-reversal/echo control. We introduce a quantum camera: an addressable boundary detector with two operationally distinct readout channels. In the weak-coupling imaging channel, detector-only calibration and a predefined $g^2$-collapse identify a controlled linear-response window in which reference-nulled detector patterns provide quantitative fingerprints of finite-size dynamical regimes. Independently, a detector reference-state retention probability gives a rigorous single-copy upper bound on Rényi-2 entanglement across the system--detector interface for a pure product preparation followed by unitary joint evolution. The retention inequality is nonperturbative in the interface coupling and requires neither the imaging operating point, a contrast-to-entanglement conversion factor, nor detailed knowledge of the bulk Hamiltonian. Exact-unitary simulations benchmark ETH-like, prethermal-like and MBL-like response patterns and audit the retention bound over a fifty-fold coupling range. The present benchmarks establish detector-local access and boundary encoding rather than an asymptotic size-compression advantage; finite-shot, readout and open-system effects remain hardware-level requirements. The protocol uses detector-level ingredients available in current programmable quantum simulators and defines a concrete experimental workflow.
\end{abstract}

\maketitle

Programmable quantum simulators have crossed a decisive threshold in scale, coherence, and controllability. Platforms based on reconfigurable atom arrays now sustain logically encoded operations and high-fidelity logical qubits, moving beyond noise-limited demonstrations toward processors that can explore many-body dynamics at the edge of classical tractability \cite{Bluvstein2024,Shaw2024,Senoo2026Mapping}. In parallel, analog neutral-atom architectures have begun to benchmark highly entangled states at sizes where correlations are genuinely nontrivial to simulate and validate \cite{Park2024Benchmark}, while rapid progress in measurement and array engineering enables high-fidelity detection and increasingly continuous, large-scale operation \cite{Ahlers2024Detection, Norcia2024Continuous}. These capabilities are complemented by new experimental primitives-such as fast in-sequence multiqubit addressing and sensing using dual-species Rydberg arrays \cite{Manovitz2024DualSpecies}, and iterative assembly techniques that expand defect-free arrays with high yield \cite{Zhang2024IterativeAssembly}. Together with recent demonstrations of complex Hamiltonian engineering in Rydberg platforms \cite{Schwarz2024Anisotropic} and scaling milestones in quantum processor experiments \cite{Google2024, Scholl2023}, the field is entering a regime often termed quantum utility, where the bottleneck shifts from building the device to \emph{verifying} what it has done.

Verification becomes intrinsically hard in this regime. The Hilbert space grows exponentially, ruling out full tomography except at small sizes, while practical verification of analog and intermediate-scale devices must contend with limited access, calibration errors, and model dependence \cite{Ware2024,Evers2024}. The practical need therefore remains for detector-local diagnostics that audit information flow and place quantitatively controlled bounds on interface entanglement without requiring bulk-state reconstruction. Such diagnostics could support cross-platform benchmarking, online calibration and drift monitoring, and auditing of boundary information leakage when bulk-wide verification is costly.

Existing approaches to probing many-body dynamics face sharp trade-offs between sample complexity, robustness, and experimental overhead. Randomized-measurement and classical-shadow methods have transformed the estimation of many observables and entanglement-related quantities \cite{Elben2023,Huang2024,McGinley2024}, but nonlinear functionals can still require substantial sampling and careful noise control. Complementary strategies based on out-of-time-ordered correlators (OTOCs) provide sensitive scrambling diagnostics, but often rely on time-reversal, interferometric, or echo-type control \cite{Domoslai2024,Swingle2016Scrambling,Swingle2018Resilience,Landsman2019Scrambling}. Probe-based schemes in which a small ancillary system senses thermalization or localization can offer experimentally friendly fingerprints, yet typically provide qualitative signatures rather than certified entanglement bounds \cite{vanNieuwenburg2016Probe}. A method that is simultaneously resource-efficient and able to certify an upper limit on system--detector entanglement without requiring a trusted bulk Hamiltonian remains notably absent.

Here we introduce \emph{detector-calibrated holographic imaging}, a detector-only workflow with two logically separate channels. The imaging channel couples an addressable quantum camera to a boundary region and uses single-copy projective measurements of the reference-nulled detector pattern to fingerprint finite-size many-body dynamics. The certification channel instead uses a detector reference-state retention probability to place a rigorous upper bound on Rényi-2 entanglement across the system--detector cut for pure-product preparation and unitary joint evolution. The central imaging observable is the detector's \emph{holographic contrast}, the spatial variance of its magnetization pattern. Detector-only calibration and a weak-coupling scaling test identify the controlled regime in which this contrast is interpreted as a dynamical-regime-sensitive boundary image. The scaling test establishes perturbative detector response; it neither bounds bulk back-action nor converts contrast into entanglement. Conversely, the retention inequality does not require weak coupling. 

\begin{figure*}[ht]
  \centering
  \includegraphics[width=0.8\linewidth]{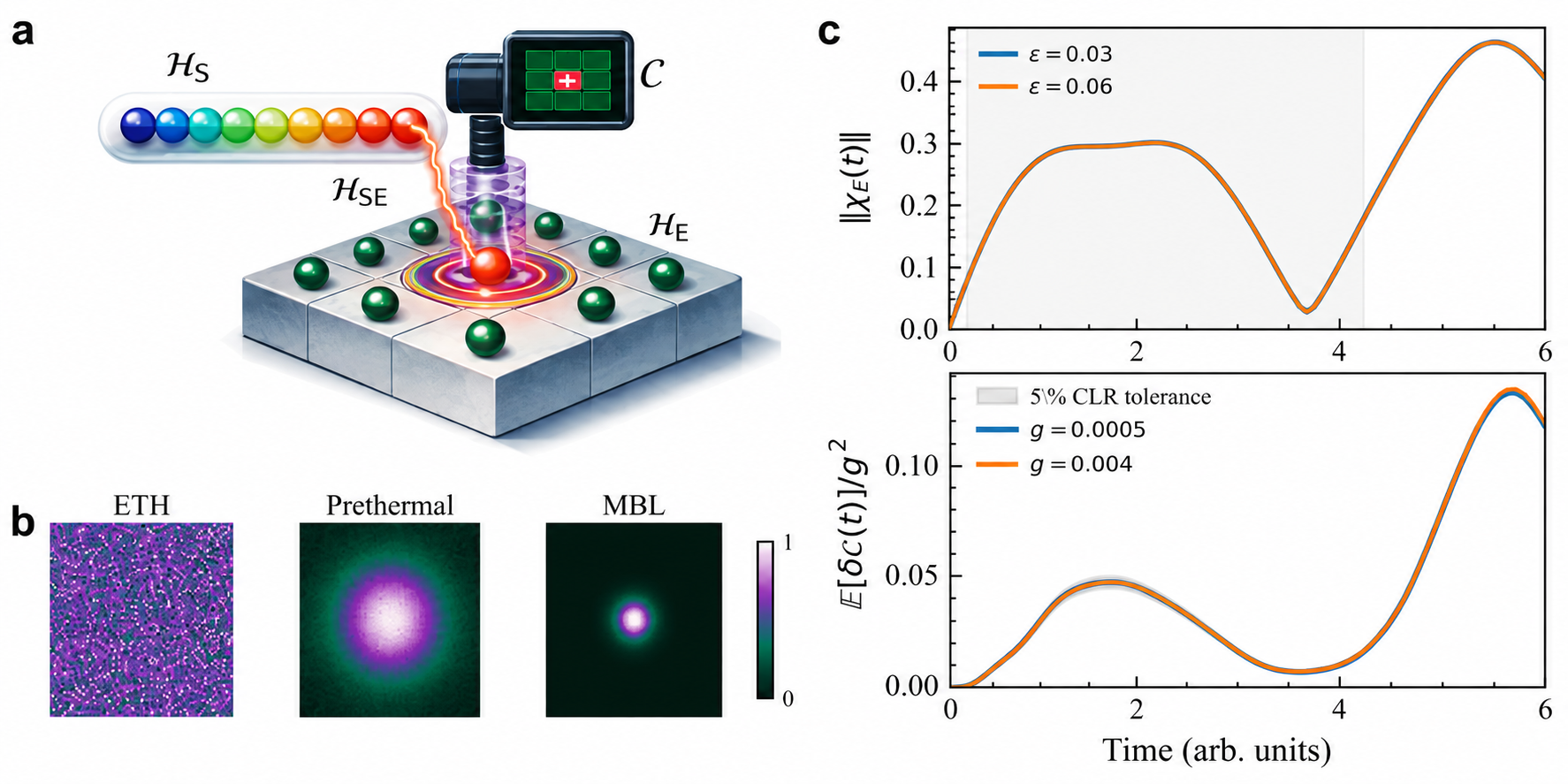}
  \caption{
    \textbf{Schematic detector-calibrated quantum camera.}
    \textbf{a,} Schematic bulk–detector interface. A 1D many-body chain (bulk $S$) is locally coupled to the central pixel of a $3\times 3$ qubit array (detector $E$). The single‑copy detector readout produces a detector-side spatial encoding of the boundary response. \textbf{b,} Representative detector snapshots for ETH-like, prethermal-like and MBL-like benchmark regimes, illustrating distinct finite-size dynamical-regime fingerprints in the detector pattern from boundary data alone.
    \textbf{c,} Top: Detector-only calibration obtained from the microscopic detector Hamiltonian $H_E$. The response norms $\|\chi_E(t)\|$ extracted from two small local kicks, $\epsilon=0.03$ and $0.06$, overlap throughout the calibration window, verifying detector-side linearity without imposing a phenomenological decay law. Bottom: Microscopic validation of the tested linear-response regime using the reference-nulled contrast $\delta\mathcal{C}(t)$ defined from the coupling-induced magnetization pattern relative to the $g=0$ evolution. The rescaled traces $\mathbb{E}[\delta\mathcal{C}(t)]/g^2$ for $g=5\times10^{-4}$ and the largest tested passing coupling $g^{*}=4\times10^{-3}$ overlap within the fixed $5\%$ CLR tolerance band. The full coupling scan is performed using unitary evolution under $H_S+H_E+H_{SE}$, so the observed $g^2$ collapse is a microscopic verification rather than an imposed response model. The calibration constants extracted here are detector-specific inputs used to identify the tested linear-response imaging regime; the entanglement upper bound is obtained independently from detector reference-state retention and is not restricted to that weak-coupling window. }
  \label{fig:schematic_camera}
\end{figure*}

The reference-state bound follows from the detector reduced state and therefore does not require a microscopic model of the bulk Hamiltonian; its explicit assumptions are a pure product preparation and unitary joint evolution. This decouples the entanglement certificate from full classical simulation while keeping its domain of validity transparent. Numerical benchmarks across finite-size ETH-like, prethermal-like and MBL-like regimes test the tightness of the detector bound and the robustness of the contrast-based dynamical fingerprints. Within the explicitly stylized cost and noise model, the information-per-cost analysis identifies parameter regimes in which detector imaging is economical relative to the representative bulk probes; it is not a hardware-specific resource claim. The demonstrated advantage is detector-local access---the present $N_S=N_E=9$ exact-unitary benchmarks do not establish asymptotic compression with $N_E\ll N_S$. The resulting protocol provides a detector-only route to dynamical-regime-sensitive boundary diagnostics together with an entanglement upper-bound certificate in neutral-atom and trapped-ion architectures, complementing ongoing advances in logically encoded processors and large-scale simulators \cite{Bluvstein2024, Shaw2024, Google2024, Ahlers2024Detection, Norcia2024Continuous}. 

\section*{Quantum Camera Model}

We introduce a quantum camera as an ancillary boundary detector that records a spatially structured response to a target many-body system. ``Holographic'' is used operationally: bulk dynamics are encoded into a detector-side boundary record, without implying a gravitational duality or direct real-space imaging of all bulk sites. The camera has two operating channels. For dynamical-regime imaging it is used in a calibrated weak-coupling linear-response window, established by a $g^2$-scaling test. For entanglement certification, detector reference-state retention yields an upper bound on system--detector Rényi-2 entanglement and does not rely on inverting the imaging signal or remaining within the imaging window. The workflow uses local single-copy detector readout, a zero-coupling calibration, and a coupling scan for the imaging channel; the formal framework and experimental workflow are summarized in Supplementary. 


To capture the essential detector–bulk architecture, we adopt a minimal spin model with the total Hamiltonian
\begin{equation}
  H = H_S + H_E + H_{SE},
  \label{eq:main_total_H}
\end{equation}
where $H_S$ describes the interacting many-body bulk, $H_E$ the ancillary quantum camera, and $H_{SE}$ their local interface (Fig.~\ref{fig:schematic_camera}a). This decomposition is both conceptual and practical: calibration probes $H_E$ alone (with $g=0$), while imaging activates $H_{SE}$ with readout restricted to the detector. The protocol avoids bulk state measurement, global random unitaries, global or bulk time reversal, or multi-copy preparation. Instead, it trades bulk state estimation for a detector-only certificate derived from the reduced detector state together with a calibrated boundary image of the dynamics.

As a representative bulk, we consider a disordered spin-$\tfrac{1}{2}$ XXZ chain of length $N_S$, a testbed for finite-size thermalizing, slow-relaxation and localization-like dynamics \cite{NandkishoreHuse2015,Abanin2019RMP,Sierant2025MBL}. Its Hamiltonian is
\begin{equation}
  H_S =
  J\sum_{k=0}^{N_S-2}
  \bigl(
    \sigma_x^k \sigma_x^{k+1}
    + \sigma_y^k \sigma_y^{k+1}
    + \Delta\, \sigma_z^k \sigma_z^{k+1}
  \bigr)
  + \sum_{k=0}^{N_S-1} h_k \sigma_z^k,
  \label{eq:main_bulk_H}
\end{equation}
where $\sigma_\alpha^k$ are Pauli operators on site $k$, $J$ sets the overall energy scale, $\Delta$ is the Ising anisotropy, and the on-site fields are drawn independently as $h_k\sim U[-W,W]$, with $W$ denoting the disorder half-width. For the finite systems simulated here, tuning the bulk parameters produces three benchmark ensembles that we denote ETH-like, prethermal-like and MBL-like. These are operational finite-size labels, not thermodynamic phase assignments. In particular, ``prethermal-like'' denotes the long-lived intermediate slow-relaxation benchmark used in the numerical analysis; no universal prethermal exponent or asymptotic prethermal phase is claimed. The fixed interface and detector then provide a common probe across regimes with markedly different transport and memory retention.

The detector $E$ is a $3\times 3$ qubit array with transverse-field Ising dynamics,
\begin{equation}
  H_E =
  -J_d \sum_{\langle i,j\rangle} \sigma_z^{(E,i)} \sigma_z^{(E,j)}
  - h_z \sum_{i} \sigma_z^{(E,i)}
  - h_x \sum_{i} \sigma_x^{(E,i)},
  \label{eq:main_det_H}
\end{equation}
where $\sigma_\alpha^{(E,i)}$ act on detector site $i$, the first sum runs over nearest neighbours of the detector graph, and $(J_d,h_z,h_x)$ are chosen so that the camera has non-trivial but well-controlled internal dynamics. Closely related Hamiltonians are realised in neutral-atom and trapped-ion platforms with local addressability and site-resolved readout \cite{Ebadi2021,Bluvstein2022,Monroe2021,Feng2023,Senoo2026Mapping}, making this model experimentally available. The modest detector size minimizes calibration and readout costs while enabling a genuine spatial boundary record, distinct from scalar readout.

The bulk and detector couple locally at a single site via a ZX-type interaction,
\begin{equation}
  H_{SE} =
  g\, \sigma_z^{(S,0)} \otimes \sigma_x^{(E,i_c)},
  \label{eq:main_interface_H}
\end{equation}
where $\sigma_z^{(S,0)}$ acts on the boundary spin of the bulk chain, $\sigma_x^{(E,i_c)}$ acts on the central detector pixel $i_c$, and $g$ is a tunable system–detector coupling. This minimal point coupling suffices to imprint bulk dynamics onto the detector, enables clean $g=0$ calibration, and supports controlled linear-response scaling tests. Because the interface samples a single bulk boundary operator, the resulting $3\times3$ pattern is a detector-side spatial encoding generated by the internal dynamics of $E$; it is not a direct real-space image of multiple bulk sites. The calibrated response and the admissible coupling window $0<g\le g_0$ characterize the dynamical-regime imaging channel. The rigorous entanglement upper bound introduced below instead uses a detector reference-state probability; it requires neither a contrast-to-entanglement conversion factor nor weak coupling.

To illustrate the camera’s principle, we perform numerical experiments where the bulk is initialized in a N\'eel state, the detector in a polarized state, and the composite system evolves under $H$. Fig.~\ref{fig:schematic_camera}b shows representative detector snapshots for three benchmark ensembles. The contrasting spreading and persistence motivate the detector-side dynamical fingerprints. These snapshots are qualitative boundary-response images, not direct images of internal bulk entanglement. The quantitative workflow therefore keeps the two claims separate: detector calibration and the predefined $g^2$-collapse control the weak-coupling imaging channel, while detector reference-state retention supplies the independent system--detector entanglement upper bound.


\subsection*{Holographic contrast}

The key quantity extracted from snapshots is the holographic contrast $\mathcal{C}(t)$, which quantifies spatial structure at time $t$: high pattern complexity correlates with large contrast, uniformity with small contrast. Critically, $\mathcal{C}(t)$ is constructed from single-copy, site-resolved detector readout-accessible in large-scale experiments where bulk-wide measurements are infeasible. Derived from site-resolved magnetizations $m_i(t)=\langle \sigma_z^{(E,i)}(t)\rangle$, it is defined as the spatial variance of these magnetizations:
\begin{equation}
\mathcal{C}(t)\;=\;\frac{1}{N_E}\sum_{i=1}^{N_E}\bigl(m_i(t)-\mu(t)\bigr)^2,
\label{eq:contrast_main}
\end{equation}
where $\mu(t)=\frac{1}{N_E}\sum_{i=1}^{N_E}m_i(t)$ is the spatial mean. This variance form is insensitive to uniform offsets (e.g., global magnetization drifts) but retains sensitivity to boundary imprint texture. For calibrated phase imaging, we do not use the uncoupled detector texture itself as the signal. Instead, after fixing the weak-coupling operating point, we analyze the coupling-induced detector field $\Delta m_i(t;g)=m_i(t;g)-m_i^{(0)}(t)$ and its reference-nulled spatial variance $\delta\mathcal C(t;g)$. The raw variance $\mathcal C(t)$ remains a useful detector diagnostic, whereas the principal phase fingerprints in Figs.~\ref{fig:results_threephase} and \ref{fig:detector_main} are constructed from the reference-nulled response. Alternative spatial kernels and preprocessing choices are discussed in the Methods and Supplementary Secs.~S1.1--S1.4.

For the $g^2$-collapse used specifically to certify the linear-response imaging regime, we distinguish the raw phase-imaging contrast above from a reference-nulled CLR contrast. We first form the coupling-induced detector response
\begin{align}
\Delta m_i(t;g):&=m_i(t;g)-m_i^{(0)}(t),\qquad \\
\Delta\mu(t;g):&=\frac{1}{N_E}\sum_{i=1}^{N_E}\Delta m_i(t;g),
\end{align}
where $m_i^{(0)}(t)$ is the detector evolution at $g=0$, and define
\begin{align}
\delta\mathcal{C}(t;g)
:=
\frac{1}{N_E}\sum_{i=1}^{N_E}
\bigl[\Delta m_i(t;g)-\Delta\mu(t;g)\bigr]^2
\ge 0.
\end{align}
The same reference-nulled quantity serves two distinct roles. First, its $g^2$ collapse is the empirical test used to identify the calibrated linear-response window. Second, once the operating point $g_{\rm img}/J=0.004$ has been fixed, $\delta\mathcal C(t;g)/g^2$ provides the background-subtracted phase-imaging signal used for the dynamical fingerprints. This use is consistent with the Kubo expansion because the controlled object is precisely the coupling difference $m_i(t;g)-m_i^{(0)}(t)$ rather than the detector's uncoupled spatial texture.

We use holographic operationally: high-dimensional bulk dynamics are encoded in a lower-dimensional boundary record. This mirrors tensor-network representations (e.g., MERA) of many-body states, where information organizes across length scales and flows to boundary degrees of freedom \cite{Vidal2008MERA,Swingle2012ERHolo}. Here, the detector acts as an explicit boundary register capturing bulk images via local coupling, with no gravitational duality assumption. Related bulk-to-boundary encoding appears in holographic code models \cite{Pastawski2015HaPPY}. This motivates detector observables that are spatially structured, coarse-graining-robust, and compatible with weak-coupling certification. Contrast naturally integrates spatial information while remaining analytically tractable in perturbative expansions.


\subsection*{Linear response and self-calibration}

Prior to bulk interaction, the camera is calibrated by decoupling it from the bulk ($g=0$), probing its impulse response over time (Fig.~\ref{fig:schematic_camera}c, upper panel), and extracting constants summarizing intrinsic relaxation-analogous to characterizing a classical camera’s sensor and shutter. These bulk-agnostic constants depend only on $H_E$ and the predefined calibration window, serving as detector inputs for the imaging analysis. Calibration fixes the coupling range maintaining linear response and a detector reference used for the retention measurement; it is not used as a universal scale factor converting first-moment contrast into entanglement. For transparency, predefined windows (shaded in Fig.~\ref{fig:schematic_camera}c) certify linear response consistently (see Methods and Supplementary Sec.~S1.3).


Bulk coupling is then incrementally activated, with linear response verified by varying $g$ and examining the scaling of the reference-nulled contrast $\delta\mathcal{C}(t;g)$. As shown in Fig.~\ref{fig:schematic_camera}c (lower panel), the microscopic traces $\mathbb{E}[\delta\mathcal{C}(t;g)]/g^2$ collapse for distinct couplings within the fixed $5\%$ tolerance, providing the empirical signature that the coupling-induced spatial detector pattern is dominated by its leading linear-response contribution. In the present microscopic scan, $g=5\times10^{-4}$ is used as the weak-coupling reference and $g^{*}=4\times10^{-3}$ is the largest tested coupling that satisfies the collapse criterion. Within $0 < g \le g_0$, the detector acts as a calibrated weak-coupling imaging probe. Practically, we select the largest tested $g^*\le g_0$ passing the collapse threshold to maximize imaging signal while retaining linear-response control; a conservative absolute remainder estimate is discussed in Supplementary Sec.~S1.5. The $g^2$ collapse verifies perturbative response of the detector channel but does not, by itself, bound the disturbance of the bulk. The validity of the retention-based entanglement certificate itself does not depend on this $g^2$ collapse.

\begin{ibox}{Calibrated contrast exhibits a $g^2$-collapse in the linear-response regime}
The linear-response check (Fig.~\ref{fig:schematic_camera}c, lower panel) is performed on the reference-nulled detector pattern rather than by substituting the Kubo correction directly into the raw variance of Eq.~\eqref{eq:contrast_main}. For weak $g$, $H_{SE}=g\,A_\partial\otimes B_c$ acts as a small drive, and the Kubo expansion gives
\[
\Delta m_i(t;g)
\equiv
m_i(t;g)-m_i^{(0)}(t)
=
g\,f_i(t)+O(g^2).
\]
Writing $\bar f(t)=N_E^{-1}\sum_i f_i(t)$, subtraction of the spatial mean gives
\[
\Delta m_i(t;g)-\Delta\mu(t;g)
=
g\,[f_i(t)-\bar f(t)]+O(g^2).
\]
Therefore the reference-nulled CLR contrast satisfies
\begin{align*}
\delta\mathcal{C}(t;g)
=&
\frac{1}{N_E}\sum_i
\bigl[\Delta m_i(t;g)-\Delta\mu(t;g)\bigr]^2\\
=&
g^2 C_2(t)+O(g^3),
\end{align*}
where
\begin{align*}
C_2(t)=\frac{1}{N_E}\sum_i [f_i(t)-\bar f(t)]^2.
\end{align*}
This makes the logical step explicit: the $O(g)$ object supplied by the Kubo expansion is the coupling-induced magnetization difference, so the $g^2$ law applies directly to its spatial variance. The microscopic collapse in Fig.~\ref{fig:schematic_camera}c is therefore a direct test of higher-order corrections. After this calibration step, the phase-imaging figures use the same reference-nulled response at the fixed operating point $g_{\rm img}/J=0.004$. The scaling test validates the tested linear-response imaging window; it is not a theorem-level certificate of negligible bulk back-action and is not used as a proof that first-moment contrast universally controls entanglement.
\end{ibox}

\subsection*{Entanglement bound}

The detector subsystem that supplies the imaging record can also provide a direct entanglement upper-bound certificate. Let
\begin{equation}
P_E^{\rm ref}(t)=\ket{\phi_E^{\rm ref}(t)}\!\bra{\phi_E^{\rm ref}(t)}
\end{equation}
be a rank-one detector reference projector fixed entirely by detector-side preparation and calibration. A simple choice is the initially prepared polarized detector state; alternatively, $P_E^{\rm ref}(t)$ may follow the calibrated $g=0$ detector evolution. Define the detector reference-state retention probability
\begin{equation}
R_E(t)=\Tr\!\left[\rho_E(t)P_E^{\rm ref}(t)\right],
\qquad
\rho_E(t)=\Tr_S[\rho_{SE}(t)].
\label{eq:main_retention}
\end{equation}
For a pure product preparation $\rho_{SE}(0)=\ket{\psi_S}\!\bra{\psi_S}\otimes\ket{\phi_E}\!\bra{\phi_E}$ followed by unitary joint evolution, the global state remains pure. Hence, $\rho_S(t)$ and $\rho_E(t)$ have the same nonzero spectrum and
\begin{equation}
\Tr[\rho_S^2(t)]=\Tr[\rho_E^2(t)].
\end{equation}
The Hilbert--Schmidt Cauchy--Schwarz inequality gives
\begin{align}
R_E^2(t)
=&
\left|\Tr[\rho_E(t)P_E^{\rm ref}(t)]\right|^2\notag\\
&\le
\Tr[\rho_E^2(t)]\,\Tr[(P_E^{\rm ref}(t))^2]\\
&=
\Tr[\rho_E^2(t)].\notag
\end{align}
Since $S_2(0)=0$ for the pure product preparation,
\begin{equation}
S_2(t)-S_2(0)
=
S_2(t)
\le
-2\log R_E(t).
\label{eq:main_bound_cumulative_main}
\end{equation}
This is the certified detector-only bound used below. It does not require an inversion of the holographic contrast, a fitted conversion factor, or detailed knowledge of $H_S$.

As a diagnostic benchmark for reference-state misalignment, one may optimize the rank-one detector projector and define
\begin{equation}
R_\star(t)
=
\max_{P:\,\mathrm{rank}(P)=1}\Tr[\rho_E(t)P]
=
\lambda_{\max}\!\bigl(\rho_E(t)\bigr).
\label{eq:main_spectral_optimum}
\end{equation}
This spectral optimum is \emph{not} required by the operational certificate above and is not used to calibrate it; identifying the maximizing projector generally requires additional detector-state information. It is nevertheless useful for diagnosing how much looseness comes from the predefined reference choice. If $d_E=\dim\mathcal H_E$, $\lambda_\star=\lambda_{\max}(\rho_E)$, $m=\lfloor1/\lambda_\star\rfloor$, and $r=1-m\lambda_\star$, then
\begin{equation}
-\log\!\left(m\lambda_\star^2+r^2\right)
\le
S_2(t)
\le
-\log\!\left[
\lambda_\star^2+\frac{(1-\lambda_\star)^2}{d_E-1}
\right].
\label{eq:main_spectral_interval}
\end{equation}
The derivation and its role as a non-operational tightness benchmark are given in Corollary~S2, in particular Eq.~(S12), of Supplementary Sec.~S1.2.

For finite sampling, let $\widehat R_E(t)$ be the fraction of $M$ detector shots yielding the chosen reference outcome after the detector-only analysis rotation associated with $P_E^{\rm ref}(t)$. Hoeffding's inequality gives the one-sided lower confidence bound
\begin{equation}
R_{\rm lo}(t)
=
\max\!\left\{
0,\,
\widehat R_E(t)
-
\sqrt{\frac{\log(1/\delta)}{2M}}
\right\},
\end{equation}
or one may use the exact Clopper--Pearson lower limit. With probability at least $1-\delta$,
\begin{equation}
S_2(t)\le -2\log R_{\rm lo}(t)
\end{equation}
whenever $R_{\rm lo}(t)>0$. Thus the rigorous certificate and the contrast-based phase image are obtained from the detector alone but play logically distinct roles: $R_E(t)$ certifies an entanglement upper bound, while $\mathcal C(t)$ characterizes the dynamical fingerprint.

If the complete detector bit-string distribution $\{p_x(t)\}$ is retained in the same analysis basis, the same data also imply the stronger population inequality
\begin{equation}
S_2(t)\le -\log\!\left[\sum_x p_x^2(t)\right]\le -2\log R_E(t),
\label{eq:main_collision_bound}
\end{equation}
because projective dephasing cannot increase purity and $\sum_x p_x^2\ge p_{\rm ref}^2$. We retain the single-outcome retention bound as the primary operational certificate because its finite-shot analysis is a simple Bernoulli problem; finite-shot certification of the collision probability requires a separate multinomial/U-statistic confidence analysis. If a time-dependent $g=0$ reference is used, its analysis rotation acts only on the detector and may be nontrivial; no global or bulk time reversal is required.

\subsection*{Finite-size dynamical-regime fingerprints (ETH-like, prethermal-like, MBL-like)}

\begin{figure}[htbp!]
  \centering
  \includegraphics[width=\columnwidth]{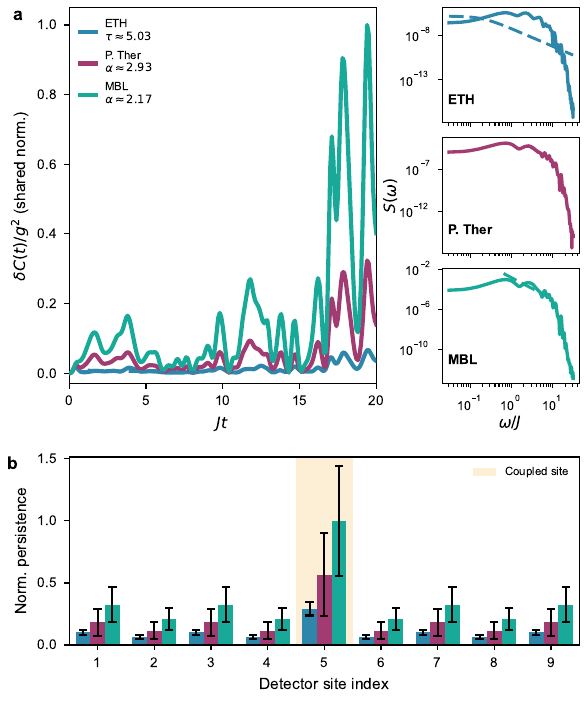}
  \caption{\textbf{Calibrated dynamical fingerprints at weak coupling.}
  \textbf{a}, Reference-nulled detector response $\delta\mathcal C(t)/g^2$ at $g/J=0.004$ for ETH-like (blue), prethermal-like (magenta), and MBL-like (teal) dynamics. The corresponding bulk parameter sets are stated explicitly in the text above and in Supplementary Sec.~S2.5. The principal curves are the raw disorder-ensemble means. A single common normalization constant, fixed by the maximum raw ensemble-mean response over the quantitative window $0\le Jt\le20$, is applied to all three benchmark regimes, preserving their relative amplitudes. The ETH early-time fit gives $\tau\simeq5.03$. The right-hand insets show Welch power spectra; dashed curves denote a Lorentzian reference for ETH and finite-window power-law fits for prethermal ($\alpha\simeq2.93$) and MBL ($\alpha\simeq2.17$). These spectral exponents are empirical finite-window descriptors rather than universal critical exponents. \textbf{b}, Site-resolved persistence of the reference-nulled detector field under one shared normalization. The coupled detector site is highlighted; vertical bars show one standard deviation across disorder realizations.}
  \label{fig:results_threephase}
\end{figure}

Throughout this section, ETH-like, prethermal-like and MBL-like denote finite-size benchmark ensembles rather than thermodynamic phase identification. The assignments are fixed by the bulk generators before detector evolution and are checked independently with bulk diagnostics in the Supplementary Information. For the central $N_S=9$ benchmark of Fig.~\ref{fig:results_threephase}, with $J=1$ setting the energy scale and $h_k\sim U[-W,W]$, the bulk parameters are ETH-like: $(\Delta,W)=(1.00,0.50)$ with no additional transverse term; prethermal-like: $(\Delta,W)=(1.08,3.00)$ together with the weak integrability-breaking perturbation $H_{\rm break}=\epsilon\sum_k\sigma_x^k$ with $\epsilon=0.12$; and MBL-like: $(\Delta,W)=(1.00,8.00)$ with no additional transverse term. These parameter choices define the finite-size benchmark labels; they are not inferred from the detector signal. The calibrated imaging point is fixed at $g_{\rm img}/J=0.004$. We form the coupling-induced detector field $\Delta m_i(t)=m_i(t;g)-m_i(t;0)$ and use the reference-nulled response $\delta\mathcal C(t)/g^2$ for the regime-resolved analysis. A single shared display normalization, defined from the maximum raw disorder-ensemble mean over the quantitative window $0\le Jt\le20$, is applied to all three traces; the underlying fits use the unnormalized data.

Figure~\ref{fig:results_threephase}a shows a systematic hierarchy in the calibrated detector response. The ETH-like trace remains weakest and is characterized on the predefined early-time window by an exponential time scale $\tau\simeq5.03$. The prethermal-like response is intermediate, while the MBL-like response is largest at late times. The spectral insets provide complementary finite-window descriptors: the fitted low-frequency power-law exponents are $\alpha\simeq2.93$ for the prethermal-like regime and $\alpha\simeq2.17$ for the MBL-like regime. We treat these exponents as empirical descriptors of the finite simulated window rather than universal critical exponents. Figure~\ref{fig:results_threephase}b shows the site-resolved persistence of the reference-nulled detector response with one shared normalization; the strongest persistence occurs at the coupled detector site and is largest for the MBL-like ensemble. Disorder-resolved peak, mean, late-time and coupled-site persistence statistics are reported in Supplementary Sec.~S2.1 and show a consistent median ordering, ETH $<$ prethermal $<$ MBL, while retaining the substantial realization-to-realization spread of the localized ensemble.

\begin{figure}[t]
    \centering
    \includegraphics[width=\columnwidth]{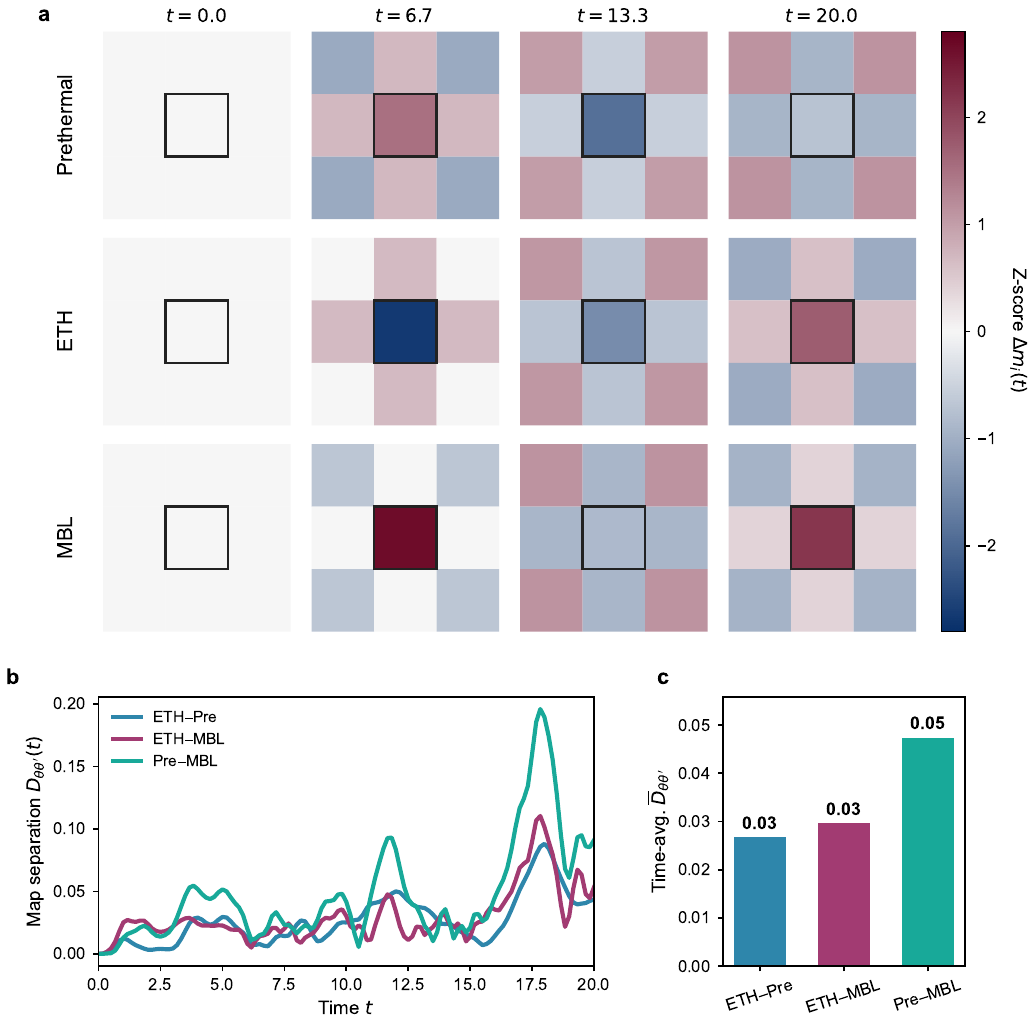}
    \caption{\textbf{Spatial detector fingerprints and their quantitative separation.}
    \textbf{a}, Ensemble-averaged reference-nulled detector snapshots $\Delta m_i(t)$ for the prethermal-like, ETH-like and MBL-like benchmarks at $t=0,6.7,13.3,20.0$. Each frame is Z-scored across the $3\times3$ detector sites only for visualization of spatial morphology; the outlined central pixel is the coupled site. \textbf{b}, Pairwise detector-map distance $D_{\theta\theta'}(t)$, evaluated from the un-Z-scored mean response vectors according to Eq.~\eqref{eq:map_distance_main}. The curves quantify separation between ensemble-mean detector images and are not interpreted as single-shot classification accuracy. \textbf{c}, Time-averaged map separation $\overline D_{\theta\theta'}$ over $0\le t\le20$, yielding approximately $0.03$, $0.03$, and $0.05$ for ETH--prethermal, ETH--MBL, and prethermal--MBL, respectively; the largest mean-image separation is prethermal--MBL.}
    \label{fig:detector_main}
\end{figure}

Figure~\ref{fig:detector_main} tests the spatial imaging content directly rather than relying on another scalar contrast curve. Panel~a shows disorder/ensemble-averaged snapshots of the reference-nulled detector field at $t=0,6.7,13.3,20.0$, Z-scored across detector sites at each time to display morphology. The Z-score removes absolute amplitude information, so these maps are interpreted only as spatial fingerprints. This complementary snapshot benchmark uses $N_S=4$ and the same $3\times3$ detector and calibrated coupling, whereas Fig.~\ref{fig:results_threephase} uses the larger $N_S=N_E=9$ composite benchmark.

To quantify the visual distinction, define the disorder-averaged response vector $r_{\theta,i}(t)=\langle\Delta m_{\theta,i}(t)\rangle_{\rm dis}/g$ for regime $\theta$ and the pairwise detector-map distance
\begin{equation}
D_{\theta\theta'}(t)
=\left[\frac{1}{N_E}\sum_{i=1}^{N_E}\bigl(r_{\theta,i}(t)-r_{\theta',i}(t)\bigr)^2\right]^{1/2}.
\label{eq:map_distance_main}
\end{equation}
Figure~\ref{fig:detector_main}b shows $D_{\theta\theta'}(t)$ for all three regime pairs. The separation is time dependent and is not presented as perfect single-shot classification. Panel~c summarizes the observation window through $\overline D_{\theta\theta'}=T^{-1}\int_0^T D_{\theta\theta'}(t)\,dt$: the time-averaged separations are approximately $0.03$ (ETH--prethermal), $0.03$ (ETH--MBL), and $0.05$ (prethermal--MBL). Thus the strongest mean-image separation in this small-system benchmark occurs between the prethermal-like and MBL-like detector patterns.

\subsection*{Bound validation}

\begin{figure}[t]
\centering
\includegraphics[width=\columnwidth]{ 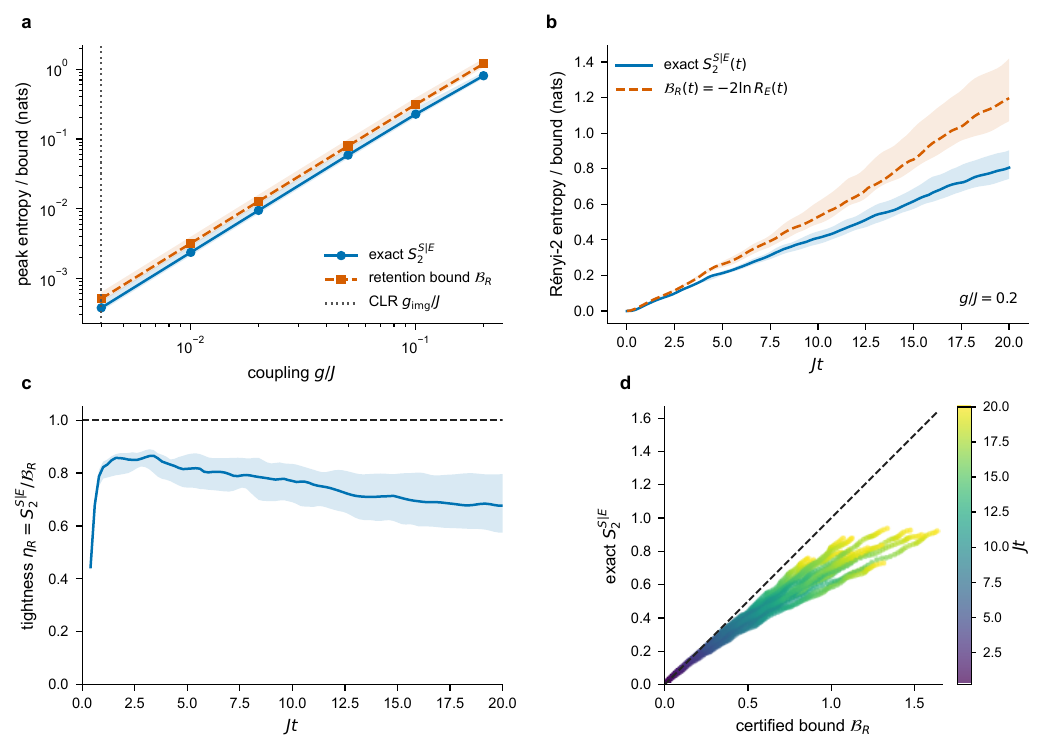}

\caption{Exact coupling audit and detector-retention entanglement certificate.
\textbf{a,} Median per-realization peak exact entropy $S_{2,\mathrm{ED}}^{S|E}$ and retention ceiling $\mathcal B_R$ over the full simulated window $0\le Jt\le20$ for the predefined couplings $g/J=\{0.004,0.01,0.02,0.05,0.10,0.20\}$; shaded bands denote the 16--84\% disorder percentiles. The dotted vertical line marks the independently calibrated CLR imaging point $g_{\rm img}/J=0.004$ and is not a validity threshold for the retention theorem. This theorem audit uses an independent detector parameterization from the phase-imaging benchmark of Fig.~\ref{fig:results_threephase}.
\textbf{b,} At the stronger-coupling retention benchmark $g_{\rm ret}/J=0.20$, the disorder median of the exact system--detector Rényi-2 entropy is compared directly with $\mathcal B_R(t)=-2\log R_E(t)$; shaded bands denote the 16--84\% disorder percentiles.
\textbf{c,} Time-resolved tightness $\eta_R=S_{2,\mathrm{ED}}^{S|E}/\mathcal B_R$ at $g_{\rm ret}/J=0.20$, shown as the disorder median with the 16--84\% interval. The dashed line marks $\eta_R=1$. The earliest points for which both numerator and denominator are near zero are omitted from the displayed ratio only; they remain included in the exact theorem audit.
\textbf{d,} Pointwise parity audit at $g_{\rm ret}/J=0.20$ using all numerically resolved disorder-realization/time pairs, colored by $Jt$. The dashed diagonal is $S_{2,\mathrm{ED}}^{S|E}=\mathcal B_R$; all audited points lie on or below it within numerical tolerance. No entanglement prefactor is fitted to the exact entropy.}

\label{fig:cert_bound}
\end{figure}

Combining the detector-only retention measurement with Theorem~S1, we construct a certified upper bound on the Rényi-2 entanglement across the system--detector cut. Figure~\ref{fig:cert_bound}a audits the exact retention certificate over the predefined coupling set $g/J=\{0.004,0.01,0.02,0.05,0.10,0.20\}$. This audit makes the two operating channels explicit: $g_{\rm img}/J=0.004$ is the independently calibrated weak-coupling point used for imaging, whereas $g_{\rm ret}/J=0.20$ in panels b--d is a stronger-coupling stress test chosen to display a nontrivial retention ceiling. The latter is not an imaging operating point and need not satisfy the CLR criterion, because the retention theorem is nonperturbative in $g$. The Fig.~\ref{fig:cert_bound} theorem audit uses an independent detector parameterization from the imaging benchmark in Fig.~\ref{fig:results_threephase}; this tests the detector-model-independent inequality under a separate Hamiltonian rather than transferring an imaging calibration between parameter sets. The validity of the entanglement upper bound does not depend on fitting the $g^2$ response or on choosing an entanglement conversion factor.

For every disorder realization and time point we evaluate the exact-diagonalization entropy

\begin{equation}
S_{2,\mathrm{ED}}^{S|E}(t)
\equiv
-\log\Tr[\rho_S^2(t)],
\qquad
\rho_S(t)=\Tr_E\rho_{SE}(t).
\label{eq:exact_SE_entropy}
\end{equation}

Thus the exact benchmark is the Rényi-2 entropy across the full system--detector bipartition; it is not the half-chain or central-bond entropy within the bulk, and we do not use it as a surrogate for internal bulk entanglement. We independently compute the detector reference-state probability $R_E(t)$. The certified curve is
\begin{equation}
S_2(t)\le \mathcal B_R(t),
\qquad
\mathcal B_R(t)=-2\log R_E(t),
\label{eq:cert_cum_bound}
\end{equation}
or its finite-shot confidence version obtained by replacing $R_E(t)$ with the lower confidence limit $R_{\rm lo}(t)$. No parameter entering $\mathcal B_R(t)$ is fitted to $S_{2,\mathrm{ED}}^{S|E}(t)$.

To quantify how conservative the certificate is, we use

\begin{equation}
\eta_R(t)=\frac{S_{2,\mathrm{ED}}^{S|E}(t)}{\mathcal B_R(t)}.
\label{eq:main_etaR_final}
\end{equation}

The ratio is displayed only where $\mathcal B_R(t)$ is numerically resolved; the earliest near-zero-denominator points are omitted from panel~\ref{fig:cert_bound}c for numerical conditioning only and remain included in the theorem audit. The theorem guarantees $\eta_R(t)\le1$ for exact unitary data under the stated initial-state assumptions. Panel~\ref{fig:cert_bound}d is therefore a pointwise audit of tightness, not a fit to the target entropy.

Using the same 16 disorder realizations at every coupling and the full window $0\le Jt\le20$, the coupling audit spans a fifty-fold range in $g/J$. The median per-realization peak $S_{2,\mathrm{ED}}^{S|E}$ rises from $3.77\times10^{-4}$ nats at $g/J=0.004$ to $0.806$ nats at $g/J=0.20$, while the corresponding median peak retention ceiling rises from $5.10\times10^{-4}$ to $1.196$ nats. At $g/J=0.20$, the median tightness over all numerically resolved seed--time points is $\eta_R=0.773$ (central $68\%$ interval $0.653$--$0.851$). No point in the predefined six-coupling audit violates $S_{2,\mathrm{ED}}^{S|E}\le\mathcal B_R$ within the numerical tolerance $5\times10^{-9}$.

For diagnosis only, we also evaluate the spectral optimum $R_\star(t)=\lambda_{\max}[\rho_E(t)]$ in exact-unitary simulations. Comparing the corresponding interval in Eq.~\eqref{eq:main_spectral_interval} with the operational retention bound separates intrinsic spectral uncertainty from looseness caused by a non-optimal but experimentally predefined reference state. The spectral optimum is not used in Fig.~\ref{fig:cert_bound}, does not enter the detector calibration, and is not counted as part of the low-overhead experimental protocol.

The retention construction is non-circular: no numerical proportionality constant is chosen from the target entropy. Detector calibration and the $g^2$ collapse remain important for the phase-imaging part of the protocol, whereas the entanglement inequality follows directly from the reduced detector state.


\paragraph*{Experimental blueprint.}
The elementary control and readout ingredients required by the present protocol are available on current quantum platforms, providing a concrete detector-level implementation blueprint rather than a completed hardware resource demonstration. In neutral-atom arrays, the required XXZ and transverse-field Ising Hamiltonians can be realized using programmable optical fields, and local addressing with optical tweezers provides the single-site ZX interface needed for the boundary coupling \cite{Ebadi2021,Bluvstein2022,Senoo2026Mapping}. In trapped-ion platforms, spin–spin interactions mediated by collective motional modes can be engineered with sequences of laser pulses, and single-ion addressing is standard, enabling the same boundary coupling \cite{Monroe2021, Feng2023}. Both platforms offer site-resolved, high-fidelity readout, which is essential for measuring detector magnetizations and performing the detector-only calibration that underpins the method. {This hardware relevance is strengthened by several recent developments. In particular, dual-species Rydberg arrays provide a natural route to realizing a boundary detector that is auxiliary, locally addressable, and minimally invasive to the bulk, while still supporting interspecies entangling primitives and state transfer \cite{Anand2024DualSpecies}. On a larger scale, continuous-operation atom-array architectures suggest that calibrated detector patches could be maintained and refreshed within long experimental sequences \cite{Lukin2025Continuous3000}, while two-dimensional trapped-ion simulators now combine large ion number with site-resolved detection in a single platform \cite{Guo2024SiteResolved2D}. These capabilities make detector-only calibration and boundary-resolved readout increasingly realistic as native features of current programmable simulators.} A concrete platform-level implementation workflow, including detector-only calibration, drift suppression, calibrated phase diagnosis, and practical experimental challenges is outlined in Supplementary Sec.~S3.

\section*{Discussion}

This work introduces a detector-calibrated quantum camera for imaging finite-size many-body dynamics and certifying an upper ceiling on interface entanglement from boundary data alone. The two claims are deliberately distinct. Reference-nulled detector patterns provide dynamical-regime-sensitive boundary images inside a calibrated weak-coupling window, whereas detector reference-state retention provides the rigorous Rényi-2 upper bound across the system--detector interface and remains valid beyond that imaging window under the theorem assumptions. The protocol does not reconstruct entanglement across internal bulk bonds. Likewise, the retention measurement is an upper-bound certificate, not a lower-bound entanglement witness and not an estimate of the exact entropy. In parallel, the detector record distinguishes finite-size ETH-like, prethermal-like and MBL-like behaviour through its temporal, spectral and spatial persistence. 

The present results are demonstrated numerically on controlled spin models rather than on hardware. A full experimental realization of the detector-calibrated workflow remains a necessary next step \cite{Ebadi2021,Bluvstein2022,Bluvstein2024,Park2024Benchmark,Scholl2023}. Moreover, the rigorous detector-retention certificate assumes a pure product preparation and unitary joint evolution; in an open experimental system, preparation and noise corrections are required before the reduced-state entropy can be identified with bipartite entanglement. It is not a full state-reconstruction protocol, nor an estimate of the exact entanglement value. Multi-point couplings, extended detectors, higher-dimensional bulks, and long-time finite-size scaling remain open problems. The composite exact-unitary benchmarks use $N_S=N_E=9$ and therefore establish detector-local access, boundary encoding and detector-side discrimination, but not an asymptotic size-compression advantage with $N_E\ll N_S$. Accordingly, ``scalable'' here refers only to the locality of the required detector access; preservation of diagnostic fidelity at increasing $N_S$ with fixed $N_E$ remains to be demonstrated. A spectral-alignment benchmark based on $\lambda_{\max}(\rho_E)$ can make the Rényi-2 interval much tighter when the detector remains nearly pure, but obtaining that optimum generally requires more detector-side information than the predefined retention measurement. We therefore use it only to diagnose reference-state misalignment, not as the operational claim of the protocol. 

The protocol is designed for the regime in which full classical verification is difficult, but local detector access remains comparatively inexpensive. This is precisely the operational setting emerging in current programmable quantum simulators, where highly entangled states and nontrivial many-body dynamics can already be prepared at scales that are challenging to benchmark directly \cite{Park2024Benchmark,Bluvstein2024,Google2024}. In such settings, a calibrated boundary detector can function as a detector-local dashboard observable. It does not replace tomography, randomized measurements, or echo-based scrambling probes. Rather, it offers a single-copy local-access diagnostic whose actual shot cost and resource advantage are hardware dependent and must be established experimentally. This complementary role is especially relevant when bulk-wide control is costly, when multi-copy preparation is impractical, or when echo protocols are fragile to calibration drift \cite{Elben2023,Huang2024,McGinley2024,Swingle2016Scrambling,Swingle2018Resilience}.

Beyond serving as a finite-size dynamical-regime diagnostic, detector-calibrated holographic imaging suggests several applications for programmable quantum simulators. First, it provides a natural tool for \emph{cross-platform benchmarking}: because the entanglement certificate depends on detector retention under the stated pure-unitary assumptions, while the phase image uses the independently calibrated weak-coupling window, the same detector-only workflow can be used to compare information-spreading behaviour across distinct hardware platforms and control settings. Second, it enables \emph{experiment-in-the-loop validation}, where the detector signal is monitored online to identify departures from the intended operating regime or to optimize control parameters adaptively during calibration and operation. Third, it offers a practical route to \emph{boundary-leakage and interface diagnostics}, for example near protected subsystems, encoded regions, or engineered couplers, where anomalous detector contrast could flag unwanted information escape before full failure is visible in global observables. More broadly, the method is well suited to regimes in which bulk-wide control or reconstruction is prohibitively expensive: it does not replace tomography, randomized measurements, or echo-based probes, but complements them by providing lightweight, single-copy phase-sensitive boundary diagnostics together with a certified upper bound on system--detector Rényi-2 entanglement under the stated assumptions.

\subsection*{Possible experimental implementations}

The protocol maps naturally onto current programmable quantum-simulation hardware. In neutral-atom platforms, the essential ingredients, reconfigurable arrays, local addressing, high-fidelity entangling operations, preparation of highly entangled states, logically encoded processing, and site-resolved detection, have all been demonstrated in recent experiments \cite{Bluvstein2024,Park2024Benchmark,Ahlers2024Detection,Shaw2024,Senoo2026Mapping}. A bulk spin chain could be encoded in a one-dimensional or quasi-one-dimensional subset of atoms, with a small boundary patch acting as the quantum camera. This geometry is especially compatible with Rydberg arrays, where coupling patterns, local control, and auxiliary sensing architectures are programmable at the single-site level \cite{Anand2024DualSpecies,Manovitz2024DualSpecies}.

A particularly attractive route is provided by dual-species Rydberg arrays, where one species realizes the bulk and the second serves as an auxiliary detector with reduced crosstalk and native interspecies coupling primitives \cite{Anand2024DualSpecies,Manovitz2024DualSpecies}. Such architectures are especially promising for detector-calibrated imaging because they naturally separate the sensing degrees of freedom from the target many-body dynamics while preserving local addressability, entangling operations, and site-resolved readout. More broadly, recent large-scale continuous-operation atom-array systems indicate that calibrated detector patches could in principle be sustained and refreshed within long experimental sequences \cite{Norcia2024Continuous,Lukin2025Continuous3000}, while recent neutral-atom architectural advances suggest that boundary-resolved diagnostics could ultimately be embedded alongside more structured logical or fault-tolerant workflows \cite{Bluvstein2024,Lukin2025FaultTolerantArchitecture}.

Trapped-ion systems offer a complementary implementation path: programmable spin dynamics, precise local readout, and recent site-resolved two-dimensional ion simulators make them well suited for detector-only calibration and systematic scans of the weak-coupling regime \cite{Guo2024SiteResolved2D,Shapira2025Programmable}. A realistic proof-of-principle would require, at minimum, a boundary detector, detector-only calibration at $g=0$, a limited coupling scan to verify the $g^2$-collapse, finite-shot/readout characterization, and comparison with short-time numerically tractable dynamics. In the longer term, the same workflow could support cross-platform benchmarking, online calibration and drift monitoring, and low-overhead diagnostics of boundary information leakage in large programmable simulators whose dynamics are increasingly difficult to verify globally \cite{Bluvstein2024,Park2024Benchmark,Lukin2025Continuous3000,Guo2024SiteResolved2D,Google2025TopologicalOrder}.

A detailed comparison with full tomography, randomized measurements/classical shadows, two-copy purity measurements, echo-based probes, and local ancillary sensing is collected in Table~S1 of Supplementary Sec.~S5, keeping the main text focused on the detector-calibrated protocol.

\section*{Methods}
{





\subsection*{Entanglement certificate}

We start from a pure product initial state
\begin{equation}
\rho_{SE}(0)
=
\ket{\psi_S}\!\bra{\psi_S}\otimes\ket{\phi_E}\!\bra{\phi_E},
\end{equation}
followed by unitary evolution under
\begin{equation}
H=H_S+H_E+H_{SE}.
\end{equation}
The reduced states are $\rho_S(t)=\Tr_E[\rho_{SE}(t)]$ and
$\rho_E(t)=\Tr_S[\rho_{SE}(t)]$. Because the global state remains pure,
$\rho_S(t)$ and $\rho_E(t)$ have the same nonzero Schmidt spectrum and hence
\begin{equation}
\Tr[\rho_S^2(t)]=\Tr[\rho_E^2(t)].
\end{equation}

Let $P_E^{\rm ref}(t)$ be any rank-one detector reference projector fixed from detector-side preparation/calibration and define
\begin{equation}
R_E(t)=\Tr[\rho_E(t)P_E^{\rm ref}(t)].
\end{equation}
Since $\Tr[(P_E^{\rm ref})^2]=1$, the Hilbert--Schmidt Cauchy--Schwarz inequality yields
\begin{equation}
R_E^2(t)
=
\left|\Tr[\rho_E(t)P_E^{\rm ref}(t)]\right|^2
\le
\Tr[\rho_E^2(t)].
\end{equation}
Therefore
\begin{equation}
S_2(t)
=
-\log\Tr[\rho_S^2(t)]
\le
-2\log R_E(t).
\end{equation}
This is the rigorous detector-only entanglement inequality used throughout the present analysis. It is an upper bound on system--detector entanglement: by itself it neither witnesses nonzero entanglement nor measures entanglement across an internal bulk cut. It requires neither a Kubo inversion nor a contrast-to-entanglement proportionality constant.

\subsection*{Detector linear response}

For the phase-imaging channel, we work in the interaction picture with respect to $H_0 := H_S + H_E$. For a detector pixel observable $M_i = \mathbb{I}_S\otimes \sigma_z^{(E,i)}$, the first-order Dyson/Kubo expansion for a product initial state gives
\begin{equation}
m_i(t) - m_i^{(0)}(t)
= g \int_0^t \chi_i(t,s)\,a(s)\,\mathrm{d}s + R_i(t),
\end{equation}
where $m_i(t)=\langle M_i(t)\rangle$, $m_i^{(0)}(t)$ is the uncoupled evolution at $g=0$, $a(s)=\Tr_S[\rho_S A_\partial(s)]$, and
\begin{equation}
\chi_i(t,s)= i\,\Tr_E\!\left(\rho_E[B_c(s),M_i(t)]\right)
\end{equation}
is the detector-only two-time response kernel. The remainder is $R_i(t)=O(g^2)$ on bounded time windows (Lemma~S4 in Supplementary Sec.~S1.4). If $[\rho_E,H_E]=0$, time-translation invariance reduces $\chi_i(t,s)$ to the usual function of $t-s$; this stationarity is not assumed for the polarized detector used in the simulations.

To connect this expansion to the $g^2$-collapse without assuming that the uncoupled detector pattern is spatially uniform, define
\begin{align*}
\Delta m_i(t;g):&=m_i(t;g)-m_i^{(0)}(t),
\\
\Delta\mu(t;g):&=\frac{1}{N_E}\sum_i\Delta m_i(t;g).
\end{align*}
The quantity used for CLR certification is then the reference-nulled spatial variance
\[
\delta\mathcal{C}(t;g)
=
\frac{1}{N_E}\sum_{i=1}^{N_E}
\bigl[\Delta m_i(t;g)-\Delta\mu(t;g)\bigr]^2.
\]
The response expression above gives
\[
\Delta m_i(t;g)-\Delta\mu(t;g)
=
g\int_0^t
\bigl[\chi_i(t,s)-\bar\chi(t,s)\bigr]a(s)\,\mathrm{d}s
+O(g^2),
\]
where $\bar\chi(t,s)=N_E^{-1}\sum_i\chi_i(t,s)$. Consequently,
\[
\delta\mathcal{C}(t;g)
=
g^2 C_2(t)+O(g^3),
\]
with $C_2(t)$ the corresponding quadratic functional of the mean-subtracted detector response kernels and the boundary signal. This is the quantity plotted as $\mathbb{E}[\delta\mathcal{C}(t)]/g^2$ in Fig.~\ref{fig:schematic_camera}c. The revised phase-imaging analysis also uses the reference-nulled response at the fixed calibrated operating point; the $g^2$ collapse itself remains the calibration criterion rather than a fitted phase separator. It certifies the weak-coupling imaging regime but is not used to infer a universal entanglement rate from first moments.

\subsection*{Detector calibration}

During calibration ($g=0$), we probe the isolated detector with a small transverse local rotation, such as the $Y$-rotation specified in Supplementary Sec.~S1.3, and record its impulse response $k_E(t)$. The response-power quantity
\begin{equation}
\kappa_E
=
\int_0^T k_E^2(t)\,\mathrm{d}t
\end{equation}
is retained as a detector-only diagnostic of the imaging channel and as a convenient monitor of detector stability. The calibrated $g^2$-collapse then identifies the coupling window in which holographic contrast is dominated by the leading weak-coupling contribution.

For the entanglement certificate, calibration instead fixes the detector reference projector $P_E^{\rm ref}(t)$. One may choose the initially prepared polarized detector state, or the calibrated $g=0$ detector trajectory if a detector-only inverse/reference analysis rotation is applied before readout. In either case, $P_E^{\rm ref}(t)$ is rank one and is fixed without bulk state reconstruction.

\subsection*{Error estimates and theoretical uncertainty}

The rigorous entanglement certificate has a direct finite-shot error budget. For each experimental repetition at time $t$, define a Bernoulli variable $X_r(t)=1$ when the detector is found in the predefined reference outcome associated with $P_E^{\rm ref}(t)$ and $X_r(t)=0$ otherwise. Then
\begin{equation}
\widehat R_E(t)=\frac{1}{M}\sum_{r=1}^{M}X_r(t)
\end{equation}
is an unbiased estimator of $R_E(t)$. Hoeffding's inequality implies that, for any $\delta\in(0,1)$,
\begin{equation}
R_E(t)
\ge
R_{\rm lo}(t)
:=
\max\!\left\{
0,\,
\widehat R_E(t)-\sqrt{\frac{\log(1/\delta)}{2M}}
\right\}
\end{equation}
with probability at least $1-\delta$. The exact one-sided Clopper--Pearson lower confidence limit may be used instead. Because $-2\log R$ is monotone decreasing,
\begin{equation}
S_2(t)\le -2\log R_{\rm lo}(t)
\end{equation}
with the same confidence whenever $R_{\rm lo}(t)>0$.

Uncertainty in $\mathcal C(t)$, its time-domain fits, and its power spectrum remains relevant to the phase-imaging analysis and is treated with the bootstrap and finite-sampling procedures specified in the Supplementary Information. Those uncertainties no longer enter the mathematical proof of the entanglement certificate.

}

\section*{Data availability}
The data that support the findings of this study are available from the corresponding author upon reasonable request.

\section*{Acknowledgements}
This work was supported in part by the National Key Research and Development Program
of China under Contract No. 2025YFA1613900, by the National Natural Science
Foundation of China (NSFC) under Grants Nos. 12475087 and 12235008.

\section*{Author contributions}
AUR conceived the original idea under the supervision of CFQ. MXL contributed substantially to the development of the conceptual framework, formulation of the key theorems, interpretation of the results, and preparation of both the initial and final manuscript drafts. MN, MYAR, AXL, YXH, and SH contributed to the critical revision of the manuscript, including the refinement of several central claims and mathematical arguments, and to the finalization of the work.

\section*{Competing interests}
The authors declare no conflict of interest.

\section*{AI use disclosure}
AI has been used exclusively for grammatical and spelling improvements.



\clearpage
\onecolumngrid

\section*{Supplementary Information: Quantum camera for imaging many-body dynamics}

\section*{S1. Detector-calibrated entanglement bounds and contrast definitions}

This section separates the two operational channels of the quantum camera. The weak-coupling imaging channel is constructed from the reference-nulled field $\Delta m_i(t;g)=m_i(t;g)-m_i(t;0)$ and, for scalar summaries, its spatial variance $\delta\mathcal C(t;g)/g^2$. The rigorous Rényi-2 upper bound is obtained independently from a detector reference-state retention probability. The imaging calibration therefore controls dynamical-regime fingerprints, whereas the retention theorem controls system--detector entanglement and is not restricted to the imaging coupling window. No claim is made that detector first moments directly measure internal bulk entanglement.

\subsection*{S1.1 Composite model, holographic contrast, and detector retention}

We consider a bulk system $S$ coupled to an ancillary detector $E$ with total Hamiltonian
\begin{equation}
H = H_S + H_E + H_{SE}.
\end{equation}
The coupling is local at the interface,
$H_{SE}=g\,A_\partial\otimes B_c$,
where $A_\partial$ acts on boundary degrees of freedom of $S$ and $B_c$ acts on a designated detector site $c$.
We assume bounded interface operators,
$\|A_\partial\|\le 1$ and $\|B_c\|\le 1$,
for the perturbative phase-imaging analysis.

For the rigorous entanglement certificate we additionally assume a pure product preparation,
\begin{equation}
\rho_{SE}(0)
=
\ket{\psi_S}\!\bra{\psi_S}\otimes\ket{\phi_E}\!\bra{\phi_E},
\label{eq:S1-product-init}
\end{equation}
followed by unitary joint evolution. The bulk Rényi-2 entropy is

\begin{equation}
S_2(t) = -\log \mathrm{Tr}\bigl[\rho_S^2(t)\bigr].
\label{eq:S1-S2-def}
\end{equation}

Measurements are performed only on the detector via site-resolved Pauli-$z$ readout
$\{\sigma_z^{(E,i)}\}_{i=1}^{N_E}$.
For a joint state $\rho(t)$, define $m_i(t)=\langle\sigma_z^{(E,i)}(t)\rangle$ and the spatial mean
$\mu(t)=\frac{1}{N_E}\sum_{i=1}^{N_E} m_i(t)$.
The holographic contrast is the spatial variance of detector magnetizations,
\begin{equation}
\mathcal{C}(t)= \frac{1}{N_E}\sum_{i=1}^{N_E} \bigl(m_i(t)-\mu(t)\bigr)^2.
\label{eq:S1-contrast-def}
\end{equation}
Equation~\eqref{eq:S1-contrast-def} defines the bare detector contrast used in the detector characterization. The calibrated phase-imaging observable in main-text Fig.~2 is instead the reference-nulled response $\delta\mathcal C(t;g)/g^2$, constructed from $\Delta m_i(t;g)=m_i(t;g)-m_i(t;0)$. Main-text Fig.~3 uses the site-resolved reference-nulled field $\Delta m_i(t)/g$ for the spatial snapshots and pairwise distances between the corresponding un-Z-scored ensemble-mean detector maps. The bare $\mathcal C(t)$ is retained only as an auxiliary detector diagnostic.

For entanglement certification, let
\begin{equation}
P_E^{\rm ref}(t)
=
\ket{\phi_E^{\rm ref}(t)}\!\bra{\phi_E^{\rm ref}(t)}
\end{equation}
be a rank-one detector reference projector fixed entirely by detector-side preparation and calibration, and define
\begin{equation}
R_E(t)
=
\Tr\!\left[\rho_E(t)P_E^{\rm ref}(t)\right],
\qquad
\rho_E(t)=\Tr_S[\rho_{SE}(t)].
\label{eq:S1-retention-def}
\end{equation}
The reference may be the initially prepared polarized detector state or a calibrated $g=0$ detector reference trajectory. The latter can be measured by applying the corresponding detector-only analysis rotation before the usual site-resolved readout.

We work in a certified linear-response window
\begin{equation}
0 < g \le g_0,
\label{eq:S1-lr-window}
\end{equation}
where $g_0$ is fixed by a detector-side coupling scan. This window controls only the dynamical-regime imaging channel; it is not an assumption needed for the retention inequality below.

\subsection*{S1.2 Detector-reference entanglement bound}

\begin{theorem}[Detector-reference Rényi-2 bound]
\label{thm:holo-compact-SI}
Assume the pure product preparation in Eq.~\eqref{eq:S1-product-init} and unitary joint evolution under an arbitrary Hamiltonian $H(t)$. Let $P_E^{\rm ref}(t)$ be any rank-one detector reference projector fixed independently of the unknown bulk state and let $R_E(t)$ be defined by Eq.~\eqref{eq:S1-retention-def}. Then, for every $t$,
\begin{equation}
\Tr[\rho_S^2(t)]
=
\Tr[\rho_E^2(t)]
\ge
R_E^2(t),
\label{eq:S1-rate-bound}
\end{equation}
and therefore
\begin{equation}
S_2(t)-S_2(0)
=
S_2(t)
\le
-2\log R_E(t).
\label{eq:S1-cumulative-bound}
\end{equation}
The result does not require a linear-response approximation, detailed knowledge of $H_S$, a contrast-to-entanglement conversion constant, time reversal, or multiple copies.
\end{theorem}

\begin{proof}
The initial state is pure and the evolution is unitary, so $\rho_{SE}(t)$ remains pure. By the Schmidt decomposition, $\rho_S(t)$ and $\rho_E(t)$ have the same nonzero eigenvalues. Hence
\[
\Tr[\rho_S^2(t)]=\Tr[\rho_E^2(t)].
\]
Let $P=P_E^{\rm ref}(t)$. Since $P$ is a rank-one projector,
$\Tr(P^2)=1$. The Hilbert--Schmidt Cauchy--Schwarz inequality gives
\[
R_E^2(t)
=
|\Tr[\rho_E(t)P]|^2
\le
\Tr[\rho_E^2(t)]\,\Tr(P^2)
=
\Tr[\rho_E^2(t)],
\]
which proves Eq.~\eqref{eq:S1-rate-bound}. Taking $-\log$ and using $S_2(0)=0$ for the pure initial bulk state gives Eq.~\eqref{eq:S1-cumulative-bound}.
\end{proof}

Operationally, $R_E(t)$ is estimated from repeated single-copy detector measurements in the predefined reference basis. No quantity entering the theorem is fitted to the exact entropy used in numerical benchmarks.

When the full outcome distribution $p_x(t)=\langle x|\rho_E(t)|x\rangle$ in that same projective analysis basis is retained, dephasing in the measurement basis gives
\begin{equation}
\sum_x p_x^2(t)\le \Tr[\rho_E^2(t)],
\end{equation}
and hence the optional tighter population bound
\begin{equation}
S_2(t)\le -\log\!\left[\sum_x p_x^2(t)\right]\le -2\log R_E(t).
\label{eq:S1_collision_bound}
\end{equation}
This refinement uses all outcomes in the chosen basis, but its finite-shot confidence analysis is multinomial (or may use an unbiased collision U-statistic) rather than the simple Bernoulli interval used for $R_E$. It is therefore reported as an optional tightening, not as a replacement for the primary retention certificate.

\begin{corollary}[Spectral-alignment benchmark]
\label{cor:spectral_alignment}
Under the hypotheses of Theorem~\ref{thm:holo-compact-SI}, define
\begin{equation}
R_\star(t)
=
\max_{P:\,\mathrm{rank}(P)=1}\Tr[\rho_E(t)P]
=
\lambda_{\max}\!\bigl(\rho_E(t)\bigr)
\equiv \lambda_\star .
\label{eq:S1_spectral_optimum}
\end{equation}
Let $d_E=\dim\mathcal H_E$, $m=\lfloor1/\lambda_\star\rfloor$, and
$r=1-m\lambda_\star$. Then the detector purity obeys
\begin{equation}
\lambda_\star^2+\frac{(1-\lambda_\star)^2}{d_E-1}
\le
\Tr[\rho_E^2(t)]
\le
m\lambda_\star^2+r^2,
\label{eq:S1_spectral_purity_interval}
\end{equation}
and therefore
\begin{equation}
-\log\!\left(m\lambda_\star^2+r^2\right)
\le
S_2(t)
\le
-\log\!\left[
\lambda_\star^2+\frac{(1-\lambda_\star)^2}{d_E-1}
\right].
\label{eq:S1_spectral_entropy_interval}
\end{equation}
\end{corollary}

\begin{proof}
The first equality in Eq.~\eqref{eq:S1_spectral_optimum} is the Rayleigh--Ritz characterization of the largest eigenvalue. For fixed $\lambda_\star$, the purity is minimized by distributing the remaining weight $1-\lambda_\star$ uniformly over the other $d_E-1$ eigenvalues, giving the left inequality in Eq.~\eqref{eq:S1_spectral_purity_interval}. It is maximized by packing the remaining weight into as few eigenvalues as permitted by the constraint that no eigenvalue exceed $\lambda_\star$: $m$ eigenvalues equal $\lambda_\star$ and one residual eigenvalue equals $r$, giving the right inequality. The entropy interval follows because $S_2=-\log\Tr(\rho_E^2)$.
\end{proof}

The corollary is used only as a \emph{spectral-alignment benchmark}. In general, determining $\lambda_{\max}(\rho_E)$ or its optimizing projector requires more detector-side information than the single predefined reference measurement of Theorem~\ref{thm:holo-compact-SI}. It therefore diagnoses the origin of looseness in the operational retention bound but does not replace that bound in the proposed experimental workflow.

\begin{corollary}[Von Neumann entanglement bound from detector retention]
\label{cor:vn_from_contrast}
Assume the hypotheses of Theorem~\ref{thm:holo-compact-SI} and let $d_E=\dim(\mathcal H_E)=2^{N_E}$. If $R_{\rm lo}(t)$ is a lower confidence bound on $R_E(t)$, define
\begin{equation}
\Pur_{\rm lo}(t)
=
\max\!\left\{R_{\rm lo}^2(t),\,\frac{1}{d_E}\right\}.
\label{eq:vn_purity_lower}
\end{equation}
Then
\begin{equation}
S_{\rm vN}\bigl(\rho_S(t)\bigr)
=
S_{\rm vN}\bigl(\rho_E(t)\bigr)
\le
S_{\max}\!\bigl(\Pur_{\rm lo}(t),d_E\bigr),
\label{eq:vn_entropy_bound}
\end{equation}
where
\begin{align}
S_{\max}(P,d)
&:= -a\log a -(1-a)\log\!\left(\frac{1-a}{d-1}\right),
\label{eq:vn_Smax_def}\\
a &= a(P,d):=\frac{1+\sqrt{(d-1)(dP-1)}}{d}.
\label{eq:vn_a_def}
\end{align}
All logs are natural.
\end{corollary}

\begin{proof}
Theorem~\ref{thm:holo-compact-SI} gives
$\Tr[\rho_E^2(t)]\ge R_E^2(t)\ge R_{\rm lo}^2(t)$, while every $d_E$-dimensional state has purity at least $1/d_E$. Maximizing the von Neumann entropy subject to a lower purity constraint gives one eigenvalue $a$ and $d_E-1$ equal remaining eigenvalues, yielding Eqs.~\eqref{eq:vn_Smax_def}--\eqref{eq:vn_a_def}.
\end{proof}

\subsection*{S1.3 Detector-only calibration of \texorpdfstring{$\kappa_E$}{kappaE}}

This subsection defines and extracts the detector response quantity $\kappa_E$. During calibration the bulk is decoupled and the detector evolves under an effective Hamiltonian
$H_E=\Omega_X X_{\rm det}+\Omega_Z Z_{\rm det}$ (platform-dependent microscopic realization; only the measurable response matters). This compact form is an effective calibration parametrization, not an additional microscopic detector Hamiltonian; the composite simulations use the transverse-field-Ising detector of the main text and the explicitly listed robustness variants in Sec.~S2.3.

Initialize the detector in $\rho_E(0)$. For the polarized $-z$ preparation used in the simulations, apply at $t=0$ a small transverse rotation, for example $U_\theta=\exp[-i\theta\sigma_y^{(E,c)}/2]$, on the calibrated detector site $c$; a $Z$-rotation would leave a $z$-polarized state unchanged up to phase. Then evolve under $H_E$.
Let $m_E(t)=\langle Z_{\rm det}(t)\rangle$. Define the linear-response kernel
\begin{equation}
k_E(t) = \frac{\partial m_E(t)}{\partial \theta}\bigg|_{\theta=0}
\approx \frac{m_E(t;\theta)-m_E(t;0)}{\theta}.
\label{eq:S2-kernel-def}
\end{equation}
The detector response power is
\begin{equation}
\kappa_E = \int_0^T k_E(t)^2\,\mathrm{d}t.
\label{eq:S2-kappa-definition}
\end{equation}
The choice of $T$ is guided by the measured decay of $k_E(t)$ (e.g., an exponential fit over the window used in Fig.~1 of the main text), after which the contribution to Eq.~\eqref{eq:S2-kappa-definition} becomes negligible.

Experimentally, $\kappa_E$ serves as a detector-side characterization of the linear-response imaging channel and as a stability diagnostic. It is not interpreted as a universal conversion factor between first-moment contrast and entanglement. The same detector-only calibration can also specify the rank-one reference projector $P_E^{\rm ref}(t)$ used in Theorem~\ref{thm:holo-compact-SI}.

\subsection*{S1.4 Finite-shot uncertainty and alternative contrast kernels}

\paragraph*{Finite-shot uncertainty of the entanglement certificate.}
At a fixed time $t$, let $X_r(t)\in\{0,1\}$ indicate whether detector shot $r$ yields the predefined reference outcome associated with $P_E^{\rm ref}(t)$. Then
\begin{equation}
\widehat R_E(t)=\frac1M\sum_{r=1}^M X_r(t).
\end{equation}
For any $\delta\in(0,1)$, Hoeffding's inequality gives
\begin{equation}
R_E(t)
\ge
R_{\rm lo}^{\rm H}(t)
:=
\max\!\left\{
0,\,
\widehat R_E(t)
-
\sqrt{\frac{\log(1/\delta)}{2M}}
\right\}
\label{eq:S3-subgaussian}
\end{equation}
with probability at least $1-\delta$. An exact one-sided Clopper--Pearson lower confidence limit may be used instead. Since $-2\log R$ decreases with $R$,
\begin{equation}
S_2(t)
\le
-2\log R_{\rm lo}(t)
\end{equation}
with the same confidence whenever $R_{\rm lo}(t)>0$. For simultaneous coverage at $N_t$ predefined time points, one may use $\delta/N_t$ pointwise (Bonferroni control) or a simultaneous bootstrap.

\paragraph*{Contrast uncertainty for phase imaging.}
At each time $t_k$, each detector pixel outcome is $\pm 1$, and finite-shot uncertainty in the estimated magnetizations propagates to $\widehat{\mathcal C}(t_k)$. The same bootstrap procedure is used for the contrast time traces, spectral estimates, and fitted phase-diagnostic parameters. These contrast uncertainties affect the imaging analysis but do not enter the proof of Theorem~\ref{thm:holo-compact-SI}.

\paragraph*{Alternative contrast definitions.}
For some detector geometries it is useful to emphasize spatial structure by applying a fixed linear kernel to the magnetization field. For example, a Laplacian-based contrast is
\begin{equation}
\widetilde{\mathcal{C}}(t)
=
\frac{1}{N_E}\sum_i \bigl(\Delta_{\rm lat} m_i(t)\bigr)^2,
\label{eq:S4-laplacian-contrast}
\end{equation}
with $\Delta_{\rm lat}$ the discrete lattice Laplacian on the detector graph. On the mean-zero subspace of a fixed connected detector graph, the ordinary variance and Laplacian-filtered contrast are norm-equivalent: there exist geometry-dependent constants $c_1,c_2>0$ such that
\begin{equation}
c_1\,\mathcal C(t)\le \widetilde{\mathcal C}(t)\le c_2\,\mathcal C(t).
\end{equation}
They are not, in general, related by one universal multiplicative rescaling because the Laplacian weights spatial modes differently. Alternative kernels therefore preserve the calibrated phase-imaging pipeline after the corresponding detector-side calibration. They are not used to alter the detector-retention entanglement theorem. In the main figures the principal calibrated phase signal is the reference-nulled response $\delta\mathcal C(t)/g^2$, while the snapshot analysis uses the site-resolved field $\Delta m_i(t)/g$ and pairwise detector-map distances. The Laplacian-filtered contrast is retained only as an auxiliary spatial diagnostic.

\begin{lemma}[Kubo-type expansion for detector pixels and $g^2$ scaling of reference-nulled contrast]
\label{lem:kubo_contrast}
Consider $H=H_0+gV$ with $H_0:=H_S+H_E$ and $V=A_\partial\otimes B_c$, and let the initial state be a product $\rho(0)=\rho_S\otimes\rho_E$. For any detector-local observable $M_i:=\Id_S\otimes\sigma_z^{(E,i)}$, define $m_i(t):=\Tr[\rho(t)M_i]$ and its uncoupled value $m_i^{(0)}(t)$. Then, on every bounded time interval,
\begin{equation}
m_i(t)-m_i^{(0)}(t)
=
g\int_0^t ds\;\chi_i(t,s)\,a(s)+R_i(t),
\label{eq:kubo_pixel}
\end{equation}
where
\begin{equation}
\chi_i(t,s)
:=
i\,\Tr_E\!\Bigl(\rho_E[B_c(s),M_i(t)]\Bigr),
\qquad
a(s):=\Tr_S\!\Bigl(\rho_S A_\partial(s)\Bigr),
\label{eq:chi_def}
\end{equation}
with $B_c(s)=e^{+iH_Es}B_ce^{-iH_Es}$ and $M_i(t)=e^{+iH_Et}\sigma_z^{(E,i)}e^{-iH_Et}$ on the detector factor. The remainder satisfies $R_i(t)=O(g^2)$ uniformly on bounded time windows. If $[\rho_E,H_E]=0$, the response kernel is time-translation invariant and may be written as a function of $t-s$; no such stationarity is assumed here.

Define the coupling-induced response
\begin{equation}
\Delta m_i(t;g):=m_i(t;g)-m_i^{(0)}(t),
\qquad
\Delta\mu(t;g):=\frac1{N_E}\sum_i\Delta m_i(t;g),
\end{equation}
and the reference-nulled contrast
\begin{equation}
\delta\mathcal C(t;g)
:=
\frac1{N_E}\sum_{i=1}^{N_E}
\bigl[\Delta m_i(t;g)-\Delta\mu(t;g)\bigr]^2.
\end{equation}
Then
\begin{equation}
\delta\mathcal C(t;g)=g^2 C_2(t)+O(g^3),
\label{eq:C_g2}
\end{equation}
where
\begin{equation}
C_2(t)=\frac1{N_E}\sum_{i=1}^{N_E}
\left(\int_0^t ds\,[\chi_i(t,s)-\overline\chi(t,s)]a(s)\right)^2,
\qquad
\overline\chi(t,s):=\frac1{N_E}\sum_i\chi_i(t,s).
\label{eq:C2_def}
\end{equation}
\end{lemma}

\paragraph*{Proof (sketch).}
In the interaction picture with respect to $H_0$, the Dyson expansion gives
\begin{equation}
\Delta m_i(t;g)
=
ig\int_0^t ds\;\Tr\!\bigl(\rho_S\otimes\rho_E\,[A_\partial(s)\otimes B_c(s),\Id_S\otimes M_i(t)]\bigr)+O(g^2),
\end{equation}
which factorizes into Eq.~\eqref{eq:kubo_pixel}. Mean subtraction preserves the $O(g)$ leading response, and squaring the reference-nulled spatial pattern yields Eq.~\eqref{eq:C_g2}. \hfill$\square$

\subsection*{S1.5 A priori criterion for breakdown of linear response and an estimate of \texorpdfstring{$g_{\max}$}{gmax}}

The $g^2$-collapse test used in the main text provides the operative empirical certification of the linear-response (CLR) window. An a priori norm estimate can still be used as a conservative check that the absolute higher-order correction remains small on a fixed time window $[0,T]$, but detector-only information does not in general provide a nonzero lower bound on the bulk-dependent first-order response. Consequently, a universal relative threshold $g_{\max}$ cannot be inferred from an upper bound on the first-order term alone.

Write
\begin{equation}
H=H_0+gV,\qquad H_0:=H_S+H_E,\qquad V:=A_\partial\otimes B_c,
\label{eq:apriori_H_split}
\end{equation}
with bounded $A_\partial$ and $B_c$. For detector-local $M_i$, the interaction-picture expansion has the form
\begin{equation}
m_i(t)-m_i^{(0)}(t)
=
ig\int_0^t ds\,\Tr\!\bigl(\rho(0)[V_I(s),M_{i,I}(t)]\bigr)+R_i(t).
\label{eq:apriori_dyson_split}
\end{equation}
A standard second-order Dyson estimate gives
\begin{equation}
|R_i(t)|
\le
\frac{g^2}{2}\int_0^t ds\int_0^t ds'\,
\bigl\|[V_I(s),[V_I(s'),M_{i,I}(t)]]\bigr\|.
\label{eq:apriori_remainder_general}
\end{equation}
Using $\|[X,Y]\|\le2\|X\|\|Y\|$ twice,
\begin{equation}
\bigl\|[V_I(s),[V_I(s'),M_{i,I}(t)]]\bigr\|
\le
4\,\|V\|^2\,\|M_i\|,
\end{equation}
and therefore, for $t\le T$,
\begin{equation}
|R_i(t)|
\le
2g^2T^2\,\|V\|^2\,\|M_i\|.
\label{eq:apriori_Ri_bound}
\end{equation}
Under the normalization $\|A_\partial\|,\|B_c\|\le1$, this reduces to $|R_i(t)|\le2g^2T^2\|M_i\|$.

If an absolute tolerated correction $\varepsilon_m>0$ is fixed a priori, a sufficient conservative condition is
\begin{equation}
g\le g_{\max}^{\rm(abs)}(T)
:=
\sqrt{\frac{\varepsilon_m}{2T^2\|V\|^2\|M_i\|}}.
\label{eq:apriori_gmax_general}
\end{equation}
This bound controls the absolute perturbative remainder; it does not guarantee that the remainder is a fixed fraction of the first-order signal when that signal is anomalously small. For this reason the experimentally relevant CLR operating window is ultimately set by the predefined $g^2$-collapse of the reference-nulled contrast. These estimates concern only the phase-imaging channel; the detector-retention inequality in Theorem~\ref{thm:holo-compact-SI} does not require weak coupling.

\section*{S2. Additional detector diagnostics and numerical validation}

This section gathers complementary numerical tests of the detector-calibrated framework. The labels ETH-like, prethermal-like and MBL-like are used as finite-size dynamical benchmarks rather than thermodynamic phase assignments. We first compare detector fingerprints with independent bulk diagnostics, then use a one-dimensional TEBD testbed as a phenomenological cross-check of co-variation between a boundary observable and bulk entanglement, and finally test robustness across detector models. The rigorous detector-retention theorem is benchmarked only in the composite system--detector simulations, where a genuine ancillary detector state is available.

\subsection*{S2.1 Detector-side diagnostics and disorder-resolved validation}

The phase-imaging analysis uses coupling-induced detector observables throughout. At the calibrated operating point $g/J=0.004$ we form $\Delta m_i(t)=m_i(t;g)-m_i(t;0)$ and the reference-nulled response $\delta\mathcal C(t)/g^2$. Main-text Fig.~2 reports disorder-ensemble means and site-resolved persistence for the $N_S=N_E=9$ composite benchmark, whereas Fig.~3 is a complementary $N_S=4$, $N_E=9$ snapshot benchmark. These figures quantify finite-size mean-response fingerprints; they are not presented as thermodynamic phase identification or single-shot classification.

\begin{figure*}[t]
  \centering
  \includegraphics[width=\textwidth]{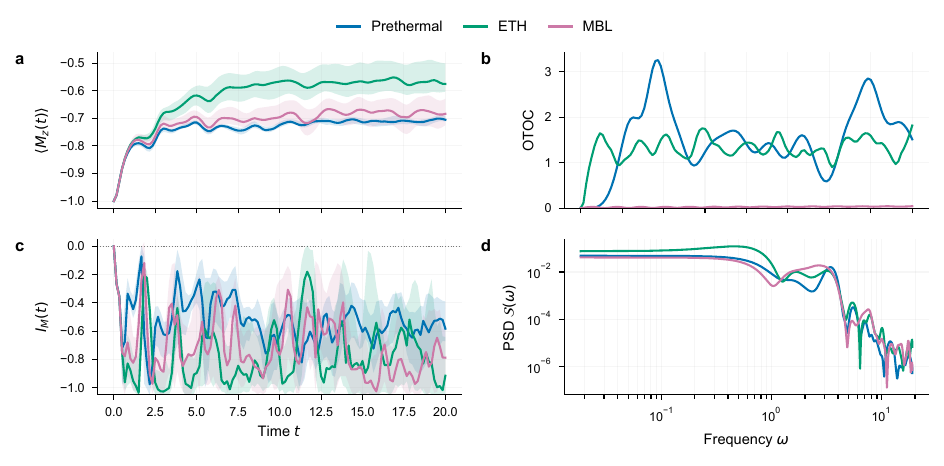}
  \caption{Supplementary detector diagnostics for the prethermal-like, ETH-like and MBL-like regimes. \textbf{(a)} Total detector magnetization, illustrating the limited discriminatory power of a single global detector observable. \textbf{(b)} OTOC of the isolated bulk, providing an independent finite-size dynamical-regime check. \textbf{(c)} Moran spatial autocorrelation of the detector pattern. \textbf{(d)} Detector spectral diagnostic. These panels are supporting diagnostics only; the main-text phase fingerprints use the calibrated reference-nulled response and detector-map separations.}
  \label{fig:supp_diagnostics}
\end{figure*}

Supplementary Fig.~\ref{fig:supp_diagnostics} provides complementary detector diagnostics. The total detector magnetization is only weakly phase selective, the isolated-bulk OTOC independently confirms the intended finite-size ETH-like/prethermal-like/MBL-like dynamical assignments, and the spatial autocorrelation and spectral diagnostics show that spatially resolved detector information contains structure not apparent in a single global scalar. These auxiliary observables are not used to define the rigorous retention bound.

\begin{figure*}[t]
  \centering
  \includegraphics[width=\textwidth]{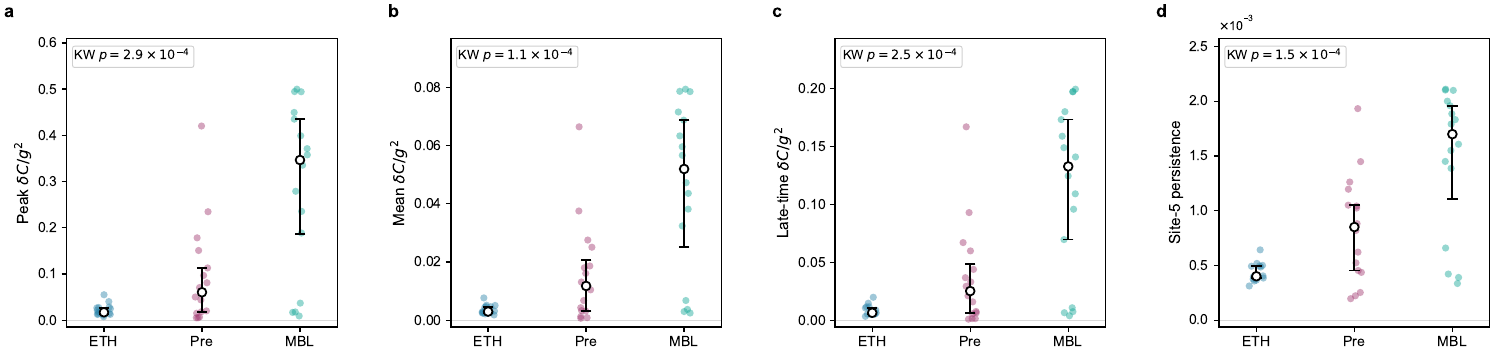}
  \caption{\textbf{Disorder-resolved statistical validation of the calibrated phase fingerprints.} \textbf{a}, Peak reference-nulled response. \textbf{b}, Time-averaged response. \textbf{c}, Late-time response. \textbf{d}, Persistence at the coupled detector site. Points are individual disorder realizations; open circles are medians and vertical bars are 95\% bootstrap confidence intervals. The corresponding global Kruskal--Wallis $p$ values are $2.9\times10^{-4}$, $1.1\times10^{-4}$, $2.5\times10^{-4}$, and $1.5\times10^{-4}$ for panels a--d, respectively. The broad MBL-like distributions are retained rather than suppressed, so the figure supports a disorder-averaged hierarchy rather than perfect realization-by-realization classification.}
  \label{fig:supp_phase_stats}
\end{figure*}

We additionally report disorder-resolved statistics for the four scalar summaries used to support Fig.~2: peak $\delta\mathcal C/g^2$, time-averaged $\delta\mathcal C/g^2$, late-time $\delta\mathcal C/g^2$, and persistence at the coupled detector site. Supplementary Fig.~\ref{fig:supp_phase_stats} displays every disorder realization together with the median and a non-parametric 95\% bootstrap confidence interval. Across all four summaries the medians follow the same ordering, ETH $<$ prethermal $<$ MBL, while the MBL-like ensemble retains visible low-response realizations. We therefore describe the result as a statistical phase-dependent hierarchy rather than complete separation of every realization.

A three-group Kruskal--Wallis test gives $p=2.9\times10^{-4}$ for peak response, $1.1\times10^{-4}$ for mean response, $2.5\times10^{-4}$ for late-time response, and $1.5\times10^{-4}$ for coupled-site persistence. These are global tests: each establishes evidence that at least one regime distribution differs, but does not by itself imply that every pair is significantly separated. We therefore make no all-pairs significance claim from these tests and use the more limited description \emph{regime-dependent statistical hierarchy} throughout.

\subsection*{S2.2 TEBD testbed and ETH-only fitted comparison in one dimension}
\label{sec:tebd-sim}

We next turn to a one-dimensional testbed in which the bulk entanglement can be computed directly. This provides a phenomenological cross-check of whether a simple boundary fluctuation diagnostic co-varies with regime-dependent entanglement growth in a setting independent of the $3\times3$ detector model; it is not a validation of the rigorous detector-retention theorem.

All simulations are performed with matrix-product-state (MPS) methods using the TenPy library. We consider a disordered spin-$1/2$ Heisenberg chain with open boundaries and $N=50$ sites, with bulk Hamiltonian
\begin{equation}
  H_S = \sum_{i=0}^{N-2}
  \bigl(
    \sigma_x^{(i)}\sigma_x^{(i+1)} +
    \sigma_y^{(i)}\sigma_y^{(i+1)} +
    \sigma_z^{(i)}\sigma_z^{(i+1)}
  \bigr)
  +
  \sum_{i=0}^{N-1} h_i \sigma_z^{(i)},
  \label{eq:supp_tebd_hs}
\end{equation}
where the on-site fields $h_i$ are drawn independently from a uniform distribution $U[-W,W]$. The three finite-size benchmark regimes are generated by tuning the disorder strength and, for the prethermal-like benchmark, adding a small transverse field: ETH-like uses $W=0.5$ (no transverse field); prethermal-like uses $W=3.0$ and
\begin{equation}
H_{\mathrm{break}} = h_x \sum_i \sigma_x^{(i)}
\end{equation}
with $h_x=0.2$; MBL-like uses $W=8.0$ (no transverse field). These labels describe the finite simulated window and are not thermodynamic phase assignments. The energy scale is fixed by the exchange couplings in Eq.~\eqref{eq:supp_tebd_hs}.

The initial state is a high-energy N\'eel product state
\begin{equation}
  \ket{\psi(0)} = \ket{\uparrow\downarrow\uparrow\downarrow\cdots},
\end{equation}
which allows substantial entanglement growth. Time evolution is generated by a second-order Trotter--Suzuki TEBD algorithm with fixed time step. We use $t_{\max}=10$, $\Delta t=0.05$, $\chi_{\max}=128$, and $\texttt{svd\_min}=10^{-9}$, averaging over $n_{\mathrm{seeds}}=10$ disorder realizations.

We probe the chain at its left boundary, treating the first spin as a single boundary probe. We define the boundary magnetization
\begin{equation}
  z_0(t) = \bigl\langle \sigma_z^{(0)}(t) \bigr\rangle,
\end{equation}
and the corresponding single-pixel fluctuation diagnostic
\begin{equation}
  \Ccontrast(t) = 1 - z_0(t)^2,
  \label{eq:supp_tebd_contrast}
\end{equation}
which should not be identified with the $N_E=1$ specialization of the spatial-variance contrast in Eq.~(5) of the main text and Eq.~\eqref{eq:S1-contrast-def}, because that spatial variance is identically zero for one pixel. Entanglement across the centre of the chain is quantified by the R\'enyi-2 entropy $S_2(t)$ of the left half, computed from the MPS entanglement spectrum at bond $i=N/2$.

For each regime and disorder realization $s$ we obtain time series $z_0^{(s)}(t_k)$ and $S_2^{(s)}(t_k)$ at times $t_k=k\Delta t$. Disorder-averaged observables are
\begin{equation}
  \Ccontrast_{\mathrm{reg}}(t_k)
  =
  \frac{1}{n_{\mathrm{seeds}}}
  \sum_{s} \bigl[1 - (z_0^{(s)}(t_k))^2\bigr],
  \qquad
  S_{2,\mathrm{reg}}(t_k)
  =
  \frac{1}{n_{\mathrm{seeds}}}
  \sum_{s} S_2^{(s)}(t_k),
\end{equation}
with standard deviations across disorder realizations shown as shaded bands.

\begin{figure*}[t]
  \centering
  \includegraphics[width=\textwidth]{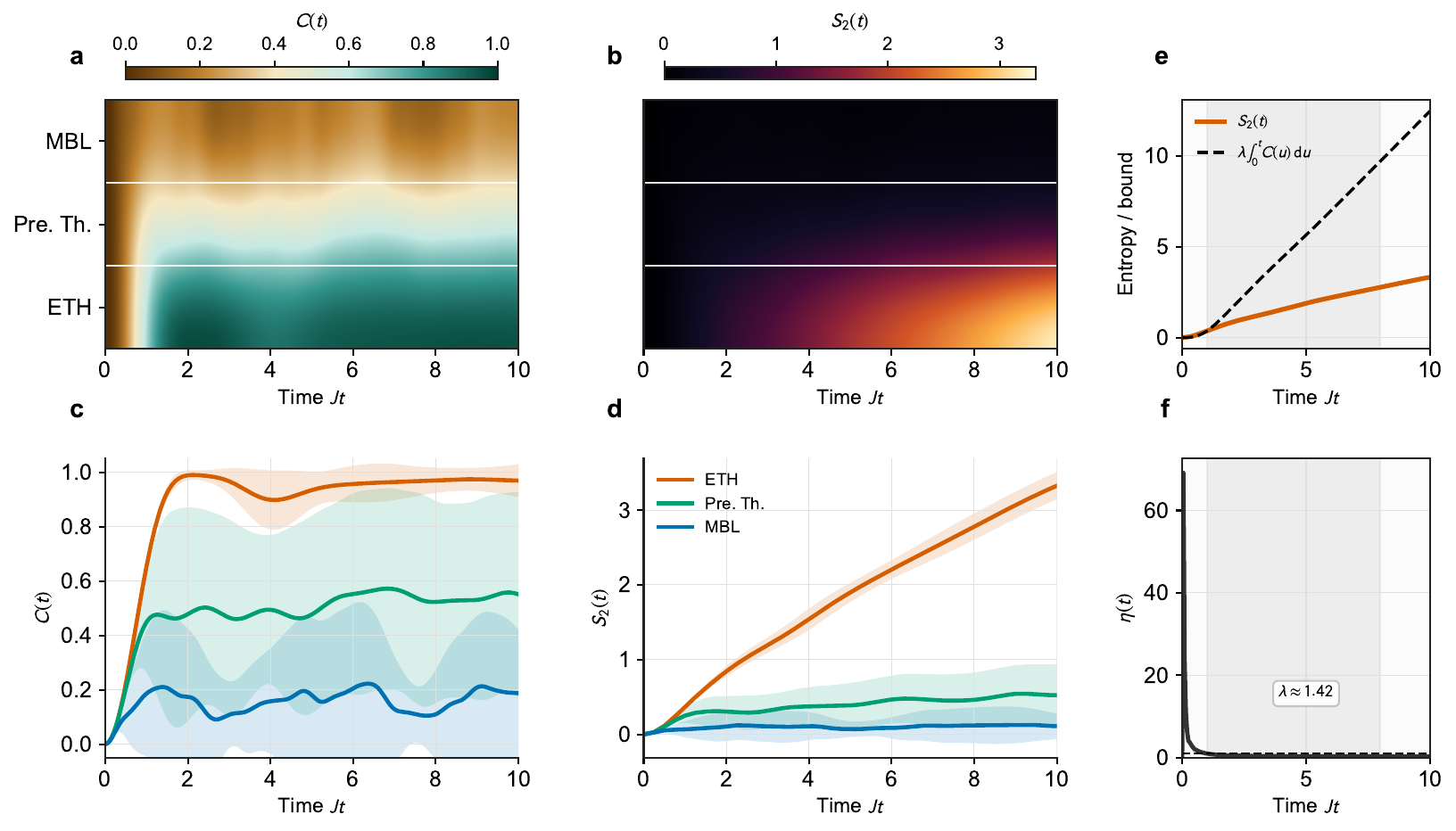}
  \caption{TEBD testbed: one-dimensional boundary-fluctuation dynamics and ETH-only fitted cumulative comparison.
  \textbf{(a)} Heatmap of the single-pixel fluctuation diagnostic $\Ccontrast_{\mathrm{reg}}(t)=1-z_0(t)^2$ for the three regimes (ETH, prethermal, MBL), averaged over $n_{\mathrm{seeds}}=10$ disorder realizations.
  \textbf{(b)} Heatmap of the disorder-averaged R\'enyi-2 entropy $S_{2,\mathrm{reg}}(t)$ for the same regimes.
  \textbf{(c)} Disorder-averaged line cuts of $\Ccontrast_{\mathrm{reg}}(t)$ with shaded bands showing the standard deviation over disorder realizations.
  \textbf{(d)} Disorder-averaged line cuts of $S_{2,\mathrm{reg}}(t)$ with shaded bands showing the standard deviation over disorder realizations.
  \textbf{(e)} ETH-only fitted cumulative comparison: disorder-averaged $S_{2,\mathrm{ETH}}(t)$ (solid) and $\mathrm{Bound}_{\mathrm{ETH}}(t)=\lambda_{\mathrm{ETH}}\int_0^t \Ccontrast_{\mathrm{ETH}}(u)\,\mathrm{d}u$ (dashed), with the fitting window shaded.
  \textbf{(f)} Ratio $\eta(t)=S_{2,\mathrm{ETH}}(t)/\mathrm{Bound}_{\mathrm{ETH}}(t)$, with $\eta(t)\le 1$ on the fitting window by construction. This fitted comparison is phenomenological and is not used as an independent certification of Theorem~\ref{thm:holo-compact-SI}. The large values visible at the earliest times occur outside the shaded fitting window, where the fitted denominator is close to zero; they are not used in the comparison.
  Simulation parameters: $N=50$, $t_{\max}=10$, $\Delta t=0.05$, $\chi_{\max}=128$, $\texttt{svd\_min}=10^{-9}$, disorder strengths $(W_{\mathrm{ETH}},W_{\mathrm{pre}},W_{\mathrm{MBL}})=(0.5,3.0,8.0)$, and prethermal transverse field $h_x=0.2$.}
  \label{fig:tebd_tebd_merged}
\end{figure*}

Supplementary Fig.~\ref{fig:tebd_tebd_merged} summarizes these TEBD results and the ETH-only numerical cumulative comparison. Panels (a,b) show regime-resolved heatmaps of $\Ccontrast_{\mathrm{reg}}(t)$ and $S_{2,\mathrm{reg}}(t)$; panels (c,d) show disorder-averaged line cuts with standard-deviation bands. Panels (e,f) show an ETH-only fitted comparison: panel (e) overlays $S_{2,\mathrm{ETH}}(t)$ with $\mathrm{Bound}_{\mathrm{ETH}}(t)$ defined in Eq.~\eqref{eq:supp_bound_eth}, and panel (f) shows the corresponding ratio on the fitting window. Because the proportionality coefficient is fitted using $S_2$, these panels are not an independent proof of the detector-retention theorem.

For the ETH regime we also include the ETH-only fitted cumulative comparison as a phenomenological benchmark. It does not implement Eq.~\eqref{eq:S1-cumulative-bound}, because the TEBD setup contains no separate ancillary detector and the proportionality coefficient is fitted using the target entropy.

We first form the cumulative integral of the ETH contrast,
\begin{equation}
  I_{\mathrm{ETH}}(t_k)
  =
  \int_0^{t_k} \Ccontrast_{\mathrm{ETH}}(u)\,\mathrm{d}u
  \approx
  \sum_{j<k}
  \frac{\Ccontrast_{\mathrm{ETH}}(t_{j+1}) + \Ccontrast_{\mathrm{ETH}}(t_j)}{2}
  \,\Delta t,
  \label{eq:supp_ietheth}
\end{equation}
using the trapezoid rule. To avoid early-time transients and late-time finite-size effects we use a fitting window $t_{\mathrm{fit,min}} \le t \le t_{\mathrm{fit,max}}$ with $t_{\mathrm{fit,min}}=1.0$ and $t_{\mathrm{fit,max}}=0.8\,t_{\max}$.

On this window we consider the ratios
\begin{equation}
  R(t_k) =
  \frac{S_{2,\mathrm{ETH}}(t_k)}{I_{\mathrm{ETH}}(t_k) + \varepsilon},
\end{equation}
where $\varepsilon$ is a small regularizer. We then define
\begin{equation}
  \lambda_{\mathrm{ETH}}
  =
  \max_{k:\, t_k \in [t_{\mathrm{fit,min}},t_{\mathrm{fit,max}}]} R(t_k),
\end{equation}
and construct the ETH-only bound
\begin{equation}
  \mathrm{Bound}_{\mathrm{ETH}}(t_k)
  =
  \lambda_{\mathrm{ETH}}\, I_{\mathrm{ETH}}(t_k),
  \label{eq:supp_bound_eth}
\end{equation}
so that $S_{2,\mathrm{ETH}}(t_k) \le \mathrm{Bound}_{\mathrm{ETH}}(t_k)$ on the fitting window by construction. Accordingly, this curve is a fitted cumulative comparison rather than an independently certified bound; its extrapolation outside the fitting window is diagnostic only.

To quantify tightness we use
\begin{equation}
  \eta(t_k)
  =
  \frac{S_{2,\mathrm{ETH}}(t_k)}{\mathrm{Bound}_{\mathrm{ETH}}(t_k) + \varepsilon}.
\end{equation}
In the TEBD data the median value of $\eta(t_k)$ lies between $0.1$ and $0.2$, with no values exceeding unity on the predefined fitting window, as enforced by the fitted construction; the ratio therefore quantifies correlation/tightness of this phenomenological comparison rather than validating the rigorous theorem.

In summary, the TEBD simulations show co-variation between the single-boundary fluctuation diagnostic in Eq.~\eqref{eq:supp_tebd_contrast} and regime-dependent bulk entanglement growth in this disordered-chain benchmark. The fitted cumulative comparison is construction-dependent and is presented only as a phenomenological correlation benchmark, logically separate from the rigorous detector-retention certificate.

\subsection*{S2.3 Robustness across detector models}

A central robustness question is whether the holographic fingerprints persist across different detector Hamiltonians. Here we test robustness across three representative detector models by moving from phenomenological detector kernels to fully microscopic unitary dynamics of a composite spin system, sampling multiple disorder realizations for each bulk--detector pair. This test supports robustness within the studied detector family rather than detector-independence in general.

We consider a random-field XXZ chain of length $N_s=9$ as the bulk (Hamiltonian as in Eq.~(2) of the main text) and a $3\times 3$ spin detector with $N_d=9$ degrees of freedom governed by a transverse-field Ising-type Hamiltonian of the form in Eq.~(3) of the main text. The bulk and detector are coupled locally at a single boundary site by the ZX-type interface
\begin{equation}
  H_{SE} = g\,\sigma_z^{(S,0)}\otimes\sigma_x^{(E,i_c)},
\end{equation}
as in Eq.~(4) of the main text, with the numerical implementation coupling the right boundary spin ($k=N_s-1$; equivalent to relabeling the open-chain boundary as $k=0$) to the detector centre and with $g=0.2J$ used for this robustness stress test. Because the detector Hamiltonians and numerical scale in this subsection differ from the Fig.~1 calibration scan, this value is not identified with the certified CLR operating point; a separate $g^2$-collapse scan would be required to certify the CLR window for each detector model. The same numerical coupling $g/J=0.20$ is used independently in Fig.~4(b--d) of the main text as the stronger-coupling retention benchmark. Its use there relies only on the exact detector-retention theorem and does not reclassify $g/J=0.20$ as a CLR imaging point. For this stress test the bulk parameters are $(W,\Delta)=(0.4,0.9)$ for ETH-like, $(3.5,1.2)$ for prethermal-like, and $(9.0,1.0)$ for MBL-like dynamics, as used in the numerical generator. For each benchmark we couple the same bulk to three detector Hamiltonians:
\begin{enumerate}
  \item a \emph{gapped} Ising-like detector (large longitudinal field, sizeable gap),
  \item a \emph{diffusive} detector with nearly SU(2)-symmetric couplings and weak quenched disorder,
  \item a \emph{TFIM-like} detector tuned near a paramagnetic regime.
\end{enumerate}
Thus only the internal couplings $(J_d,h_x,h_z)$ in $H_E$ are changed between detector models.

\begin{figure}[htbp!]
  \centering
  \includegraphics[width=\columnwidth]{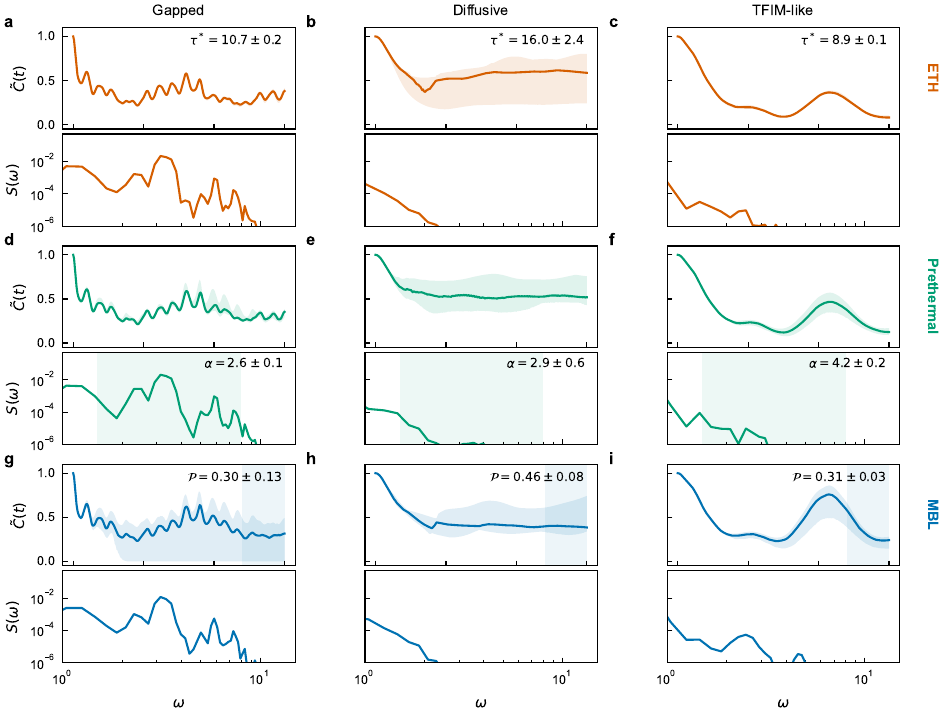}
  \caption{\textbf{Detector-model stress test of the finite-size dynamical fingerprints at $g/J=0.20$.} Each cell contains the median normalized detector contrast $\widetilde{\mathcal C}(t)$ (top) and the corresponding median Welch power spectrum $S_{\widetilde{\mathcal C}}(\omega)$ (bottom) for $N_s=N_d=9$. Rows correspond to ETH-like, prethermal-like, and MBL-like bulk dynamics; columns correspond to gapped, diffusive, and TFIM-like detector Hamiltonians. Shaded bands around the time traces display realization-to-realization spread, and the lightly shaded analysis windows indicate the predefined intervals used for the prethermal spectral fit and MBL plateau extraction. The ETH integrated relaxation times are $\tau^{*}\simeq10.7\pm0.2$, $16.0\pm2.4$, and $8.9\pm0.1$. The prethermal fitted exponents are detector dependent, $\alpha\simeq2.6\pm0.1$, $2.9\pm0.6$, and $4.2\pm0.2$, while the MBL-like late-time plateaus remain finite, $\mathcal P\simeq0.30\pm0.13$, $0.46\pm0.08$, and $0.31\pm0.03$. The figure therefore supports qualitative robustness of the finite-size fingerprints across the tested detector family, not detector-independent equality of the extracted numerical parameters.}
  \label{fig:supp_universality}
\end{figure}

For each of the nine bulk--detector combinations we perform exact unitary evolution using QuTiP, starting from a product state $\ket{\Psi(0)}=\ket{\psi_S(0)}\otimes\ket{\psi_E(0)}$ with a N\'eel state in the bulk and an alternating computational-basis product state in the detector, matching the numerical generator used for this robustness-only stress test. This initialization differs from the polarized detector used in the main calibrated imaging benchmark and is therefore not used to transfer the Fig.~1/2 calibration. We record detector magnetizations
\begin{equation}
  m_i(t) = \bigl\langle \sigma_z^{(E,i)}(t)\bigr\rangle,
  \qquad i=1,\dots,N_d,
\end{equation}
and form the variance-based holographic contrast
\begin{equation}
  \widetilde{\mathcal{C}}(t)
  \equiv
  \frac{1}{N_d}\sum_{i=1}^{N_d} \bigl(m_i(t)-\mu(t)\bigr)^2,
  \qquad
  \mu(t)=\frac{1}{N_d}\sum_{i=1}^{N_d} m_i(t),
\end{equation}
which matches Eq.~\eqref{eq:S1-contrast-def} (the tilde indicates evaluation on the microscopic detector). From $\widetilde{\mathcal{C}}(t)$ we compute the power spectral density $S_{\widetilde{\mathcal{C}}}(\omega)$ using Welch's method (Sec.~S1.4). For each bulk--detector pair we repeat for $N_{\text{seed}}=6$ disorder realizations and summarize contrast traces and spectra by disorder medians.

\begin{figure*}[t]
  \centering
  \includegraphics[width=\textwidth]{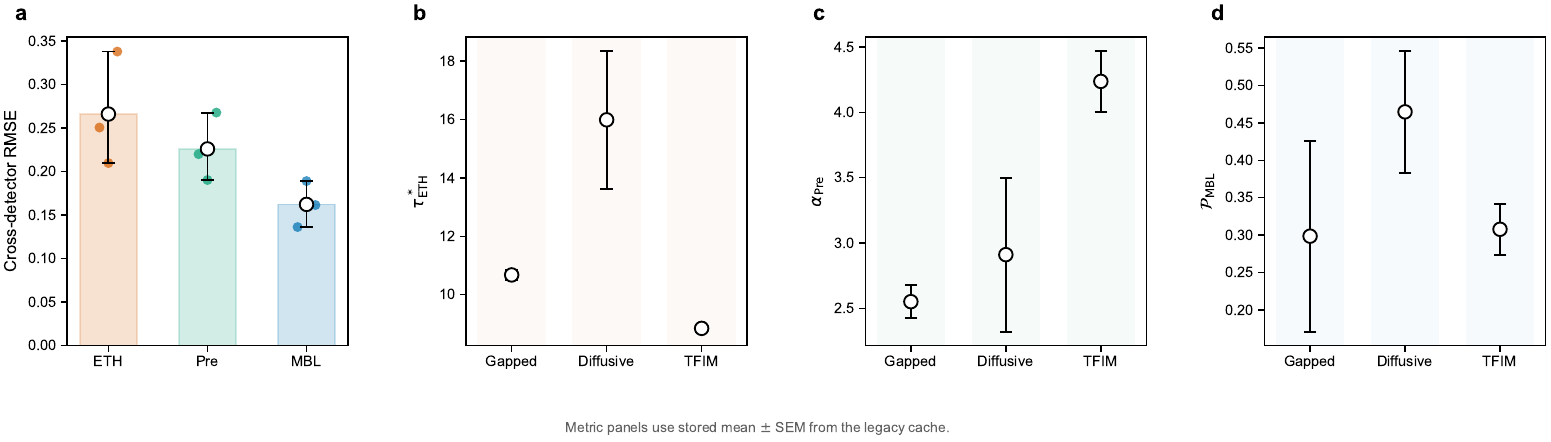}
  \caption{\textbf{Cross-detector quantitative summary of the robustness stress test.}
  \textbf{a}, Cross-detector trace RMSE for the ETH-like, prethermal-like, and MBL-like regimes. For each regime, the three colored points are the pairwise RMSE values between the median normalized traces of the gapped, diffusive, and TFIM-like detectors; the open circle is their mean and the vertical bar spans the minimum-to-maximum pairwise value. \textbf{b}, ETH integrated relaxation time $\tau^{*}_{\rm ETH}$ for the three detector Hamiltonians. \textbf{c}, Prethermal finite-window spectral exponent $\alpha_{\rm Pre}$ across the same detectors. \textbf{d}, MBL-like late-time plateau $\mathcal P_{\rm MBL}$. Panels b--d show the mean $\pm$ standard error over disorder realizations. The detector dependence is intentionally retained: the figure tests whether the qualitative regime-specific fingerprints persist across this restricted detector family, not whether the extracted numerical parameters are universal.}
  \label{fig:universality_validations}
\end{figure*}

To connect with the summary statistics in the main text and Fig.~\ref{fig:universality_validations}, we extract three regime-sensitive quantities:
\begin{itemize}
  \item an ETH timescale
  \begin{equation}
    \tau^{*}
    =
    \int_0^{T_{\mathrm{ETH}}} \widetilde{\mathcal{C}}(t)\,\mathrm{d}t,
  \end{equation}
  \item an MBL plateau height
  \begin{equation}
    \mathcal{P}
    =
    \frac{1}{T_{\mathrm{tail}}}
    \int_{T_{\mathrm{tail}}}^{T_{\max}}
    \widetilde{\mathcal{C}}(t)\,\mathrm{d}t,
  \end{equation}
  \item a prethermal spectral exponent $\alpha$ obtained from a linear fit to
  \begin{equation}
    \log S_{\widetilde{\mathcal{C}}}(\omega)
    \approx
    -\alpha \log \omega + \text{const}
  \end{equation}
  on a predefined intermediate-frequency band $\omega\in[\omega_{\min},\omega_{\max}]$.
\end{itemize}
The analysis windows and fit bands are held fixed across detector models, following the criteria in Secs.~S1.3--S1.4 and S2.2.

Figure~\ref{fig:supp_universality} shows the resulting $3\times 3$ grid of detector traces and spectra. The comparison is qualitative rather than a claim of detector-independent numerical universality. In the ETH-like row the relaxation profile and integrated time scale are detector dependent, with $\tau^{*}\simeq10.7\pm0.2$, $16.0\pm2.4$, and $8.9\pm0.1$ for the gapped, diffusive, and TFIM-like detectors, respectively. In the prethermal-like row all three detector models retain an extended finite-window spectral falloff, but the fitted exponents are detector dependent: $\alpha\simeq2.6\pm0.1$, $2.9\pm0.6$, and $4.2\pm0.2$. In the MBL-like row a nonzero late-time plateau persists for all three detectors, with $\mathcal P\simeq0.30\pm0.13$, $0.46\pm0.08$, and $0.31\pm0.03$. Thus the robust statement is the persistence of qualitatively distinct finite-size fingerprints across the tested detector family, while their quantitative time scales, exponents, and plateau heights remain detector dependent.

Figure~\ref{fig:universality_validations} provides a compact cross-detector summary derived from the same detector-model ensemble used in Fig.~\ref{fig:supp_universality}. Panel~a reports the pairwise root-mean-square spread of the median normalized time traces across detector models for the ETH-like, prethermal-like, and MBL-like regimes. The colored points are the three detector-pair RMSE values; the open circle denotes their mean and the vertical span covers the minimum-to-maximum pairwise spread. Panels~b--d show the phase-specific summary statistics across the gapped, diffusive, and TFIM-like detector models: the ETH integrated relaxation time $\tau^{*}$, the prethermal spectral exponent $\alpha$, and the MBL-like late-time plateau $\mathcal P$, respectively. Panels~b--d report the mean and standard error over disorder realizations. The quantitative values depend appreciably on detector Hamiltonian, so Fig.~\ref{fig:universality_validations} is interpreted as a cross-detector robustness summary rather than evidence for universal detector-independent parameter values.

Our numerical tests are performed on controlled spin models with $N_s=9$ bulk spins and $N_d=9$ detector spins and a representative but restricted family of detector Hamiltonians. Figures~\ref{fig:supp_universality} and \ref{fig:universality_validations} therefore establish robustness only within this tested family and operating point; they do not imply detector-independent universal values of $\tau^{*}$, $\alpha$, or $\mathcal P$. Extending the analysis to larger systems, higher dimensions, additional phases, and more heterogeneous detector architectures remains an important direction for future work.

{
\subsection*{S2.4 Theoretical framework: detector-calibrated holographic imaging}

\emph{Architecture and assumptions., }
We consider a composite system comprising a bulk $S$ (target) and a detector $E$ (camera),
with total Hamiltonian $H = H_S + H_E + H_{SE}$ (Eq.~(1) of the main text).
The bulk generator $H_S$ may be disordered or unknown.
For phase imaging we use the bounded local interface
\begin{equation}
H_{SE} = g\,A_{\partial}\otimes B_c,
\end{equation}
with $\|A_{\partial}\|\le 1$ and $\|B_c\|\le 1$ after absorbing known scale factors into $g$.
The detector Hamiltonian $H_E$ must be characterizable in isolation (at $g=0$), but is otherwise arbitrary.

\emph{Holographic contrast., }
The detector produces site-resolved snapshots from which we form the holographic contrast
$\mathcal{C}(t)$ (Eq.~(5) of the main text), defined as the spatial variance of the measured
magnetizations after subtracting their instantaneous mean. By construction, $\mathcal{C}(t)$ is
insensitive to spatially uniform offsets, while retaining coupling-induced spatial structure.

\emph{Certified linear-response (CLR) regime., }
The protocol is operated in a weak-coupling regime in which detector observables admit a controlled
expansion in the interface strength $g$. In this regime the leading coupling-induced correction to each local detector
magnetization is linear in $g$, implying that the \emph{reference-nulled} contrast obeys $\delta\mathcal{C}(t;g)=g^2 C_2(t)+O(g^3)$.
The CLR window $0<g\le g_0$ is identified empirically by a coupling scan: rescaled traces
$\mathbb{E}[\delta\mathcal{C}(t;g)]/g^2$ collapse within a predefined tolerance over the analysis window. After the operating point is fixed inside this window, the phase-fingerprint analysis uses the same reference-nulled response, while the raw $\mathcal C(t)$ is retained only as an auxiliary detector diagnostic.

\emph{Detector-reference entanglement bound., }
For the rigorous certificate, the composite system is prepared in a pure product state and evolves unitarily. A rank-one detector reference projector $P_E^{\rm ref}(t)$ is fixed by detector-side preparation/calibration and
\begin{equation}
R_E(t)=\Tr[\rho_E(t)P_E^{\rm ref}(t)].
\end{equation}
Theorem~\ref{thm:holo-compact-SI} gives
\begin{equation*}
S_2(t)-S_2(0)
\le
-2\log R_E(t).
\end{equation*}
The certificate is independent of any contrast-to-entanglement conversion factor. The $g^2$ collapse provides the empirical criterion for the weak-coupling linear-response imaging regime but does not by itself provide a quantitative bound on bulk back-action, whereas the entanglement inequality follows directly from detector retention and does not require detailed knowledge of $H_S$.

\subsection*{S2.5 Numerical implementation}

The phase-imaging figures use two explicitly separated numerical benchmarks. For Fig.~2 of the main text, the composite system has $N_S=N_E=9$ qubits, with the detector arranged as a $3\times3$ open grid. The detector parameters are $(J_d,h_z,h_x)=(1,0.6,1.05)J$ and the calibrated imaging coupling is $g/J=0.004$. The bulk is initialized in a N\'eel product state and the detector in the fully polarized $-z$ state. We use 16 disorder realizations for each dynamical regime. For reproducibility, the bulk generators used for this central benchmark are specified explicitly. With $J=1$ and $h_k\sim U[-W,W]$, the ETH-like ensemble uses $\Delta=1.00$ and $W=0.50$ with no additional transverse term. The prethermal-like ensemble uses $\Delta=1.08$ and $W=3.00$ together with $H_{\rm break}=\epsilon\sum_k\sigma_x^k$ at $\epsilon=0.12$. The MBL-like ensemble uses $\Delta=1.00$ and $W=8.00$ with no additional transverse term. These Hamiltonian parameters and regime labels are fixed before detector evolution; no detector observable is used to tune or relabel a trajectory after simulation. The labels therefore refer to finite-size benchmark ensembles rather than thermodynamic phase assignments. The time-independent sparse Hamiltonian is propagated with a Krylov matrix-exponential method (\texttt{scipy.sparse.linalg.expm\_multiply}) in memory-limited chunks; the final state norm is monitored as a numerical stability check. Trajectories were generated beyond the displayed range, but Fig.~2 and all quoted regime-analysis quantities use the common window $0\le Jt\le20$.

The $g=0$ reference required for $\Delta m_i(t)$ is computed exactly from the isolated detector. Since the system and detector factorize at $g=0$, this reference requires only one $N_E=9$ detector evolution and is independent of the bulk disorder realization. For every coupled trajectory we form
\begin{equation}
\Delta m_i(t)=m_i(t;g)-m_i(t;0)
\end{equation}
and
\begin{equation}
\delta\mathcal C(t)=\frac{1}{N_E}\sum_i\left[\Delta m_i(t)-\overline{\Delta m}(t)\right]^2.
\end{equation}
The main phase trace is $\delta\mathcal C(t)/g^2$. The three raw disorder-ensemble means are divided by a single common display scale, chosen as the largest raw ensemble-mean value within $0\le Jt\le20$; no separate phase-by-phase normalization is used. Fits and statistical tests are carried out on the unnormalized saved arrays. Welch spectra use only resolved frequencies at or above the fundamental segment resolution.

For Fig.~3 of the main text we use a complementary smaller bulk, $N_S=4$, coupled to the same $N_E=9$ detector at $g/J=0.004$. The archived final dataset records $(J_d,h_z,h_x)=(1,0.6,1.05)J$ and the 16 averaging seeds $11$--$26$ for this snapshot benchmark. We use this figure only to test the spatial morphology and mean-map separation of the calibrated detector response; it is not used to define a separate phase boundary or to alter the theorem-level entanglement claim. Sixteen realizations are averaged for the displayed reference-nulled detector maps. Each snapshot is Z-scored across detector sites at fixed time only for visualization of spatial morphology. Quantitative comparison uses the un-Z-scored mean response vectors $r_{\theta,i}(t)=\langle\Delta m_{\theta,i}(t)\rangle_{\rm dis}/g$ and the pairwise distance
\begin{equation}
D_{\theta\theta'}(t)=\left[\frac{1}{N_E}\sum_i\bigl(r_{\theta,i}(t)-r_{\theta',i}(t)\bigr)^2\right]^{1/2}.
\end{equation}
The time-averaged quantity $\overline D_{\theta\theta'}$ is the numerical integral of this distance over $0\le t\le20$ divided by the interval length. Because these are distances between disorder-averaged maps, they quantify mean-image distinguishability; they are not single-shot classification accuracies.

For the detector-retention entanglement certificate we additionally compute
\begin{equation}
R_E(t)=\Tr\!\left[\rho_E(t)P_E^{\rm ref}(t)\right],
\qquad
\rho_E(t)=\Tr_S\ket{\Psi(t)}\!\bra{\Psi(t)},
\end{equation}
using a predefined rank-one detector reference projector. This quantity is evaluated independently of the phase-imaging observables and requires no fitted contrast-to-entanglement conversion factor.

\subsection*{S2.6 Error propagation}
\label{sec:methods_error_propagation}

The certified detector-retention bound is
\begin{equation}
\mathcal B_R(t)
=
-2\log R_E(t),
\label{eq:methods_B_def}
\end{equation}
or, for finite detector sampling,
\begin{equation}
\widehat{\mathcal B}_R^{(\delta)}(t)
=
-2\log R_{\rm lo}(t),
\label{eq:methods_B_hat}
\end{equation}
where $R_{\rm lo}(t)$ is a one-sided lower confidence limit for the true detector reference-state probability.

\paragraph*{Finite-shot estimator.}
At each time point, let $K(t)$ be the number of reference outcomes among $M$ detector shots. Then
\begin{equation}
K(t)\sim{\rm Binomial}\!\left(M,R_E(t)\right),
\qquad
\widehat R_E(t)=K(t)/M.
\end{equation}
We use an exact one-sided Clopper--Pearson lower confidence limit (or the analytic Hoeffding lower limit of Sec.~S1.4) and propagate it through the monotone map $R\mapsto-2\log R$. No numerical time integration or uncertainty in $\kappa_E$ enters the rigorous entanglement certificate.

\paragraph*{Disorder and sampling uncertainty.}
When disorder averaging is reported, we keep two uncertainty sources distinct: binomial sampling uncertainty in $R_E(t)$ for each realization and realization-to-realization disorder fluctuations. The former is handled by the one-sided confidence limit; the latter is summarized by disorder quantiles or a bootstrap over disorder realizations. For simultaneous coverage over a predefined time grid, the pointwise confidence level is adjusted as described in Sec.~S4.

\paragraph*{Interpretation.}
The response constant $\kappa_E$ and the $g^2$-collapse are used for phase-imaging calibration and do not enter the mathematical entanglement prefactor. The numerical validation is therefore non-circular: $R_E(t)$ is obtained from detector data alone, and $\mathcal B_R(t)$ is compared with exact-diagonalization $S_2(t)$ only after the certificate is fixed.

\paragraph*{Mutual-information estimator.}
Mutual information between the phase label (prethermal/ETH/MBL) and detector-based features is estimated by discretising the feature space and computing
\begin{eqnarray}
I(\Theta;F) = \sum_{\theta,f} p_{\theta,f}\,\log\frac{p_{\theta,f}}{p_\theta p_f},
\end{eqnarray}
where $\Theta$ denotes the phase label and $F$ the chosen feature or feature vector. The same binning scheme is used for all features to permit fair comparison. Because a plug-in discretized mutual-information estimator can be upward biased at finite sample size, the reported numerical values are interpreted as descriptive in-sample estimates rather than unbiased population mutual information; their strongest use here is the relative comparison obtained with the same binning procedure. For the present $3\times16=48$ samples, the absolute values are not used as a formal significance test. A bias-sensitive validation would require, at minimum, shuffled-label null tests and binning-sensitivity or held-out checks; no such numerical result is inserted here without the underlying feature-level data.}

\section*{S3. Experimental blueprint: holographic contrast and detector-retention certification}

\paragraph{Goal.}
The procedure is designed around control and readout primitives available in neutral-atom Rydberg arrays and trapped-ion chains with site-resolved readout and programmable couplings~\cite{Ebadi2021,Scholl2021nature,Bluvstein2022,Senoo2026Mapping,Saffman2010rmp,BlattRoos2012NatPhys,Monroe2021,Guo2024SiteResolved2D}. This section is an implementation blueprint, not a demonstration of hardware-level sample complexity; a realization must additionally quantify preparation, finite-shot, readout and open-system errors.

\paragraph{System mapping.}
The bulk $S$ is a one-dimensional spin chain with platform-tunable disorder and anisotropy,
\begin{equation}
H_S \;=\; J \sum_{\langle i,j \rangle} \bigl(\sigma_x^i \sigma_x^j + \sigma_y^i \sigma_y^j + \Delta \sigma_z^i \sigma_z^j\bigr) + \sum_i h_i \sigma_z^i,\qquad h_i\sim U[-W,W],
\label{eq:S3_HS}
\end{equation}
Here $W$ is the disorder half-width; $W=0$ recovers a uniform longitudinal-field-free realization, while nonzero $W$ is required when emulating the disordered finite-size localization regime used in the numerical model.
The detector $E$ is a $3\times 3$ patch governed by a transverse-field Ising model,
\begin{equation}
H_E \;=\; -J_E \sum_{\langle i,j \rangle \in E} \sigma_z^i \sigma_z^j + \Gamma \sum_{i \in E} \sigma_x^i,
\label{eq:S3_HE}
\end{equation}
and is locally coupled to the bulk through a single ZX interface,
\begin{equation}
H_{SE} = g\, \sigma_z^{(S,0)} \otimes \sigma_x^{(E,c)},
\label{eq:S3_HSE}
\end{equation}
where $c$ labels the central detector site. Typical parameters on current devices support $g/J \sim 10^{-2}{-}10^{-1}$ and fields large enough to open a single-particle gap on $E$~\cite{Ebadi2021,Scholl2021nature,Bluvstein2022,BlattRoos2012NatPhys,Monroe2021}. The imaging and retention channels need not use the same coupling: imaging requires a device-specific coupling inside the empirically verified CLR window, whereas the retention inequality remains valid at stronger coupling under the pure-product/unitary assumptions.

\paragraph{Detector-only calibration.}
Calibration is performed with $S$ idle ($g=0$). Prepare $E$ in a polarized state, run a short Ramsey-like sequence to probe linear response, and record site-resolved outcomes $s_i(t)\in\{\pm1\}$. Averaging over repetitions yields the magnetization vector $\mathbf m(t)$; project to mean-zero via $P$ to obtain $P\mathbf m(t)$. Fit an envelope of the form
\begin{equation}
\|P\mathbf m(t)\|_2 \;\le\; \Lambda_E k_E(t),
\label{eq:S3_env}
\end{equation}
choosing $k_E(t)=e^{-\Delta_E t}$ for a gapped detector or $k_E(t)=(1+t/\tau_d)^{-d/2}$ for a diffusive response. Extract $\Delta_E$ from the log--linear slope and $\Lambda_E$ from the peak envelope. Bound the integrated response power by an estimate of $\kappa_E$ (e.g., $\kappa_E \le \Lambda_E^2/(2\Delta_E)$ for the exponential kernel, or its IR-regularized analogue). Estimate the initial slew $\Theta_E$ from early-time finite differences. Using the programmed $H_S$, one may additionally record a boundary energy/commutator scale as a diagnostic. However, without a nonzero lower bound on the bulk-dependent first-order detector response, these detector-side quantities do not determine a universal relative linear-response threshold. A conservative absolute remainder criterion is given in Sec.~S1.5, while the operative value of $g_0$ is defined empirically as the largest tested coupling satisfying the predefined $g^2$-collapse tolerance. The same $g=0$ calibration also fixes the rank-one reference projector $P_E^{\rm ref}(t)$ used for the detector-retention certificate. The weak-coupling criterion is not required for the entanglement theorem.

\paragraph{Acquisition and drift suppression.}
For each time point $t_k$, interleave two circuits under identical imaging conditions: a reference circuit with $g=0$ (or a strong-ETH reference) and a target circuit with parameters $(g,\Delta,W)$. Compute residuals
\begin{equation}
\delta m_i(t_k)=m_i^{\rm ON}(t_k)-m_i^{\rm REF}(t_k),
\label{eq:S3_residual_m}
\end{equation}
and the drift-nulled contrast
\begin{equation}
\delta \mathcal C(t_k)=\frac{1}{N_E}\sum_i\bigl(\delta m_i(t_k)-\delta\mu(t_k)\bigr)^2,
\label{eq:S3_deltaC}
\end{equation}
with $\delta\mu(t_k)$ the spatial mean. This subtraction cancels static pixel non-uniformity and slow drifts. If needed, apply a small-amplitude lock-in modulation to $g(t)$ at frequency $\Omega\ll\Delta_E$ and demodulate $\delta\mathcal C(t)$ at $\Omega$ to suppress $1/f$ noise.

For entanglement certification, each repetition also records whether the detector is found in the predefined reference state $P_E^{\rm ref}(t_k)$. If a time-dependent $g=0$ reference is used, apply the corresponding detector-only analysis rotation before the standard site-resolved measurement. The fraction of reference outcomes estimates $R_E(t_k)$, from which the certified bound is obtained as $-2\log R_{\rm lo}(t_k)$. No additional bulk measurement is required. For a general entangled time-dependent reference state, implementing this rank-one projector can require a nontrivial detector-only analysis unitary. The protocol remains single-copy, but the depth, fidelity and calibration cost of this detector-only rotation must be included in any hardware-specific resource accounting. This operation is distinct from reversing the bulk many-body dynamics; claims of ``no time reversal'' therefore mean no global or bulk time reversal, not zero detector-control overhead.

\paragraph{Spectral estimation and predefined fits.}
Sample $N_t\sim 10^2$ time points over a total duration $T\sim 20/J$, so that the Nyquist frequency exceeds $\Delta_E$ and the minimum resolvable frequency lies well below $\min\{\Delta_E,\tau_{\rm mix}^{-1}\}$. Compute a one-sided Welch periodogram $S_{\mathcal C}(\omega)$ from demeaned $\delta\mathcal C(t)$ using Hann windows with 50\% overlap and segment length $\approx N_t/2$~\cite{Welch1967}. Only frequencies at or above the fundamental resolution $\omega_{\min}=2\pi/T_{\rm seg}$ of the Welch segment are eligible for quantitative spectral fits; lower displayed axis range, if any, is not interpreted. Fit domains are predefined: an early-time window (about $6$--$42\%$ of $T$) for exponential decay in ETH; a mid-time window (about $20$--$80\%$ of $T$) for algebraic decay in the prethermal regime; a mid-frequency band (about $8$--$30\%$ of Nyquist) for the prethermal slope; and a low--mid band (about $2$--$35\%$ of Nyquist) for MBL infrared enhancement. Mark $1/\widehat{\tau}_*$ from the early-time fit as a vertical reference on $S_{\mathcal C}(\omega)$ to visualize the ETH shoulder.

\paragraph{Calibrated phase diagnosis.}
Phase decisions use the calibrated imaging quantities $(\Delta_E,\Lambda_E,\kappa_E,g)$ and the measured $\delta\mathcal C(t)$ and $S_{\mathcal C}(\omega)$; these phase tests are separate from the retention-based entanglement certificate. For ETH, accept when the fitted rate obeys $\widehat{\tau}_*^{-1}\gtrsim \min\{\Delta_E,\tau_{\rm mix}^{-1}\}$ and the low-frequency spectral mass below $\omega_c\le\Delta_E$ is below the calibrated bound implied by the detector kernel and $g^2\kappa_E$. For the prethermal regime, require an algebraic time-domain decay together with stable enhanced low-frequency spectral weight on the predefined fit bands. The time-domain exponent $\beta$ and spectral exponent $\alpha$ are reported separately; no universal identity between them is assumed for the finite, windowed transient. For MBL, accept when the late-time mean of $\delta\mathcal C(t)$ is strictly positive above a preset threshold and the integrated low-frequency power exceeds the calibrated floor. Confidence intervals for rates and slopes are obtained by nonparametric bootstrap over shots and disorder seeds~\cite{Efron1979,Efron1994}.

\paragraph{Shot budget and robustness.}
For contrast estimation, the $N_E$ pixel outcomes within a single shot may be correlated, so they cannot in general be counted as $N_E$ independent samples. Treating the $M$ experimental repetitions as independent vector-valued shots, a bounded-differences argument for the plug-in spatial variance gives the conservative form
\begin{equation}
\Pr\!\left(|\widehat{\mathcal C}(t_k)-\mathcal C(t_k)|\ge \epsilon+M^{-1}\right)
\le 2\exp\!\left[-\frac{M\epsilon^2}{32}\right],
\label{eq:S3_subgauss}
\end{equation}
which allows arbitrary correlations among detector pixels within each shot. In the numerical analysis we use bootstrap propagation for the actual contrast traces and fitted phase statistics. Local noise channels on $S$ or $E$ perturb the phase-imaging features: the ETH bottleneck rate shifts by $O(\gamma_0)$ and the prethermal window shortens by a factor $1+O(\gamma_0/\Delta_E)$. The rigorous retention theorem itself assumes unitary joint evolution; open-system noise therefore requires a separate correction rather than a simple recalibration of $\kappa_E$. REF--ON subtraction mitigates SPAM drifts; frames with loss or heating are masked in $P$ before forming $\delta\mathcal C(t)$.

\subsection*{Experimental challenges and mitigation strategies}
\label{sec:exp_challenges}

We highlight three practical issues that arise in real devices and summarize mitigation steps that preserve the detector-only workflow and the certified analysis.

\paragraph*{Readout noise and finite sampling.}
Detector readout returns binary outcomes $s_i(t)\in\{\pm1\}$ for each pixel $i$ and time $t$; empirical magnetizations $\widehat m_i(t)$ and the resulting empirical contrast $\widehat{\mathcal C}(t)$ are therefore computed from finite samples. The pixels within one shot may be correlated, so the generic independent sample size is $M$, not $MN_E$. A conservative bounded-differences result for independent repetitions is
\begin{equation}
\Pr\!\Bigl(\bigl|\widehat{\mathcal C}(t)-\mathcal C(t)\bigr|\ge\epsilon+M^{-1}\Bigr)
\le
2\exp\!\left[-\frac{M\epsilon^2}{32}\right],
\label{eq:exp_subgaussian_C}
\end{equation}
where the $M^{-1}$ term conservatively covers the plug-in variance bias. Stronger $N_E$-dependent scaling requires an additional assumption or measured bound on inter-pixel correlations. For the entanglement certificate, the relevant finite-shot variable is instead Bernoulli: the detector either is or is not found in the reference state. A one-sided binomial lower confidence limit $R_{\rm lo}(t)$ is propagated directly through $\mathcal B_R(t)=-2\log R_{\rm lo}(t)$. No time integration is required. For simultaneous coverage on a predefined time grid, use Bonferroni-adjusted pointwise intervals or a simultaneous bootstrap. Increasing $M$ and/or using modest time averaging reduces the sampling contribution without changing the protocol.

\paragraph*{Calibration drift and slow experimental drifts.}
Detector calibration parameters (e.g.\ $\kappa_E$ and the linear-response window $g\le g_0$) can drift due to slow changes in laser intensities, magnetic fields, temperature, or readout efficiencies. To suppress drift without accessing the bulk, we recommend an interleaved reference strategy: alternate the target sequence at coupling $g$ with a detector-only reference (e.g.\ $g=0$ or a fixed baseline setting) on the same time grid, and form residuals as in Eqs.~\eqref{eq:S3_residual_m}--\eqref{eq:S3_deltaC}. This cancels static pixel offsets and common-mode drifts. We further recommend periodic re-estimation of $\kappa_E$ for the imaging channel and periodic verification of the reference projector $P_E^{\rm ref}(t)$ and its readout fidelity for the entanglement certificate. If significant drift is observed within a run, the phase-imaging analysis window can be restricted to intervals over which the $g^2$-collapse and calibration diagnostics remain within predefined tolerances.

\paragraph*{Sensitivity to coupling inhomogeneity.}
In real devices the interface coupling may vary across runs or across nominally identical sites, e.g.\ $g\to g+\delta g$ due to spatial inhomogeneity, crosstalk, or calibration error. This uncertainty directly affects the weak-coupling imaging condition and can degrade the $g^2$ collapse. We therefore choose the operating point $g^*$ conservatively and include coupling uncertainty when testing the linear-response criterion. The detector-retention entropy inequality does not contain a factor $1/g^2$ and is therefore not rescaled by coupling uncertainty; however, a changed coupling changes the physical state and hence the measured $R_E(t)$ itself. If multiple boundary couplers are used, per-site coupling maps can be incorporated into the imaging calibration before forming the contrast.

\paragraph{Reporting.}
For each dataset, report the calibration tuple $(\Delta_E,\Lambda_E,\kappa_E,\Theta_E)$, the operating ratio $g/g_0$, the time trace with shaded fit windows, the Welch PSD with shaded fit bands and a line at $1/\widehat{\tau}_*$, fitted parameters with bootstrap confidence intervals, and the detector-only phase call with stated Type-I/II risks~\cite{Welch1967,Efron1979,Efron1994}. For the entanglement certificate, additionally report the chosen reference projector, the number of retention shots, the confidence level, $R_{\rm lo}(t)$, and the resulting $-2\log R_{\rm lo}(t)$ bound, together with the pure-product/unitary assumptions.

\section*{S4. Statistical reporting for the certified bound}

At each predefined time point, let $K(t)$ be the number of detector reference outcomes among $M$ shots. The estimator $\widehat R_E(t)=K(t)/M$ is binomial. We report a one-sided $(1-\delta)$ Clopper--Pearson lower confidence limit $R_{\rm lo}(t)$ for the true retention probability and the corresponding certified Rényi-2 ceiling
\begin{equation}
\mathcal B_R^{(\delta)}(t)
=
-2\log R_{\rm lo}(t).
\label{eq:S4_retention_bound}
\end{equation}
If simultaneous-in-time coverage is required over $N_t$ predefined points, we use $\delta/N_t$ in each pointwise interval (Bonferroni control) or a simultaneous binomial bootstrap.

For numerical validation with exact unitary data, the tightness ratio

\begin{equation}
\eta_R(t)=\frac{S_{2,\mathrm{ED}}^{S|E}(t)}{\mathcal B_R(t)},
\qquad
S_{2,\mathrm{ED}}^{S|E}(t)=-\log\Tr[\rho_S^2(t)],
\quad
\rho_S(t)=\Tr_E\rho_{SE}(t).
\label{eq:S4_eta_final}
\end{equation}

The ratio is summarized by its disorder median and central $68\%$ interval only where $\mathcal B_R(t)$ is numerically resolved. The earliest near-zero-denominator points are omitted from the displayed ratio in Fig.~4(c) of the main text for numerical conditioning only; they are not removed from the theorem audit. This quantity characterizes tightness and is not used to calibrate the bound. Contrast-integration and spectral-fit uncertainties remain separate from the retention certificate.

For the exact-unitary validation in Fig.~4, we use $N_S=N_E=9$, $J=1$, $\Delta=1$, $W=0.5$ with $h_k\sim U[-W,W]$, detector parameters $(J_d,h_z,h_x)=(0.35,1.10,0.55)$, 16 fixed disorder realizations shared across all couplings, and 101 time points over $0\le Jt\le20$. This detector parameterization is intentionally independent of the $(J_d,h_z,h_x)=(1,0.6,1.05)J$ phase-imaging benchmark used for main-text Fig.~2: Fig.~4 tests the retention theorem under a separate detector Hamiltonian rather than transferring an imaging calibration between parameter sets. The detector reference is the independently generated uncoupled trajectory
\begin{equation}
\ket{\phi_E^{\rm ref}(t)}
=
e^{-iH_Et}\ket{\phi_E(0)},
\label{eq:S4_reference_trajectory_final}
\end{equation}
and no information from $S_{2,\mathrm{ED}}^{S|E}$ enters its construction. Panel~4(a) audits the predefined set $g/J=\{0.004,0.01,0.02,0.05,0.10,0.20\}$ using the per-realization peak over $0\le Jt\le20$; the same disorder fields are used at every coupling. The independently calibrated imaging point is $g_{\rm img}/J=0.004$, whereas panels~4(b--d) use $g_{\rm ret}/J=0.20$ as a stronger-coupling benchmark of the retention theorem. At $g/J=0.20$, the median per-realization peak exact entropy is $0.806$ nats and the median peak ceiling is $1.196$ nats; over all numerically resolved seed--time points the median tightness is $0.773$ with central $68\%$ interval $0.653$--$0.851$. Across the full six-coupling audit, $\max(S_{2,\mathrm{ED}}^{S|E}-\mathcal B_R)=0$ to the stored numerical precision and no violation is observed within the audit tolerance $5\times10^{-9}$.

\section*{S5. Information-per-cost comparison of imaging, OTOC and purity diagnostics}

\subsection*{S5.1 Comparison with existing many-body probes}

For completeness, the qualitative method comparison is collected here adjacent to the quantitative information-per-cost analysis, placing the protocol's access requirements and limitations in context.

\begin{table*}[t]
\centering
\small
\caption{\textbf{Detector-calibrated holographic imaging compared with other probes of many-body dynamics.}
The table shows what each method gives, what it needs, and what limits scaling.}
\label{tab:probe_comparison_advanced}

\renewcommand{\arraystretch}{1.08}
\setlength{\tabcolsep}{6pt}

\begin{tabular*}{\textwidth}{@{\extracolsep{\fill}} p{2.8cm} p{2.8cm} p{3.1cm} p{2.9cm} p{2.9cm} @{}}
\toprule
\textbf{Probe} &
\textbf{Access / overhead} &
\textbf{What it gives} &
\textbf{What it needs} &
\textbf{Main limit} \\
\midrule

Full tomography
&
Global access; many settings
&
State estimate $\hat{\rho}$
&
Good calibration; many settings
&
Exponential Hilbert-space growth
\\

Randomized measurements / classical shadows \cite{Elben2023,Huang2024,McGinley2024}
&
Random control; many shots
&
Observables; sometimes entropy estimates
&
Reliable random unitaries; noise control
&
Shot cost grows with size and noise
\\

Two-copy interference / SWAP \cite{Daley2012TwoCopy,Islam2015Entanglement}
&
Two matched copies; interference
&
$\mathrm{Tr}(\rho^2)$ or $S_2$
&
Matched copies; coherent interference
&
Scaling identical-copy preparation
\\

OTOC / Loschmidt echo \cite{Swingle2016Scrambling,Domoslai2024,Landsman2019Scrambling}
&
Global echo-type control
&
Scrambling or reversibility witness
&
Time reversal; low drift
&
Fragile echo control
\\

Local probe / ancillary sensing \cite{vanNieuwenburg2016Probe}
&
Local or boundary probe access
&
Usually a qualitative signature
&
Model-based interpretation
&
Weak quantitative link to entanglement
\\

\midrule
\textbf{Detector-calibrated holographic imaging (this work)}
&
\textbf{Boundary-only detector access; single-copy detector readout; detector-only calibration; predefined coupling scan}
&
\textbf{Certified upper bound on Rényi-2 entanglement from detector retention; phase-sensitive boundary fingerprints from contrast}
&
\textbf{Pure product preparation and unitary joint evolution for the rigorous entanglement certificate; calibrated weak-coupling window for phase imaging}
&
\textbf{Retention bound can become loose; open-system corrections are required in noisy hardware}
\\

\bottomrule
\end{tabular*}
\end{table*}

Detector-calibrated holographic imaging sits between local probes and full global verification. With a calibrated boundary detector and single-copy readout, it gives a dynamical fingerprint of the bulk together with a conservative upper bound on system--detector entanglement. The two roles are separated mathematically: contrast provides the fingerprint, while detector reference-state retention provides the rigorous bound. Its demonstrated strength is detector-local access and theoretical control; asymptotic size compression with fixed $N_E\ll N_S$ is not established by the present exact-unitary benchmarks.

\subsection*{S5.2 Information-per-cost model and adaptive benchmark}

The holographic contrast is intended as a detector-local probe of dynamics. To examine its potential experimental economy, we compare detector-based imaging to two representative bulk diagnostics, an out-of-time-ordered correlator (OTOC) and half-chain purity, using an explicitly stylized information-per-cost benchmark. We combine assumed cost/noise models with signal templates obtained from exact-diagonalization dynamics of a disordered XXZ chain across three finite-size regimes. The aim is not to establish a hardware-independent resource advantage, but to identify modeled parameter regions in which detector imaging can be competitive at fixed classification confidence. Purity is included as a representative multi-copy benchmark with deliberately conservative scaling \cite{Daley2012TwoCopy,Islam2015Entanglement}. This cost study concerns regime-discrimination efficiency and is independent of the mathematical validity of the detector-retention entanglement certificate.

\begin{figure*}[htbp!]
  \centering
  \includegraphics[width=\fullfigwidth]{ 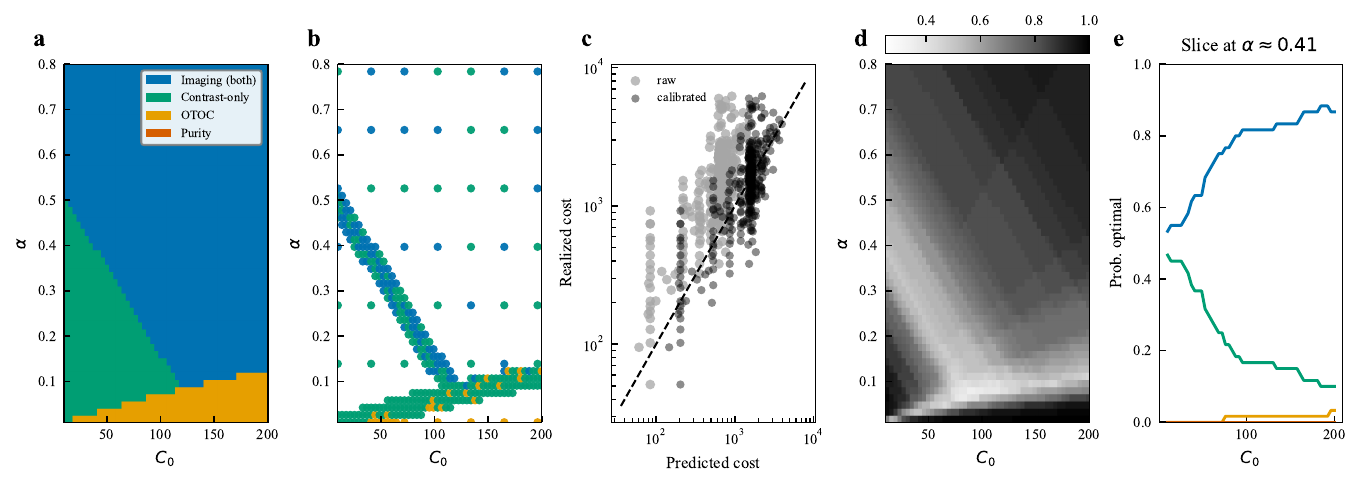}
  \includegraphics[width=\fullfigwidth]{ 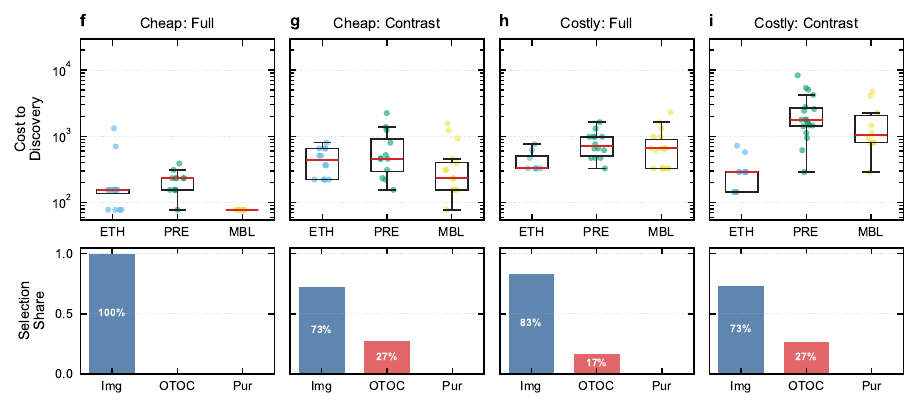}
  \caption{\textbf{Information-per-cost comparison of imaging, OTOC and purity diagnostics:
  decision maps, calibration/robustness, and two-regime benchmarks.}
  \emph{(a--e) Decision maps and robustness diagnostics in the $(C_0,\alpha)$ plane.}
  \textbf{(a)} Analytic “winner” map obtained by comparing, for each method $m$, the maximal information-per-cost proxy $I_m^*/C_m$ over measurement time. Methods shown are Imaging (both contrast and imbalance), contrast-only (ablation of the imbalance channel at fixed imaging cost), OTOC, and purity.
  \textbf{(b)} Empirical dominant protocol chosen by an adaptive Bayesian agent that selects measurements to minimize total cost at fixed posterior confidence. The mixed (bluish/greenish) band indicates a low-margin region where Imaging (both) and contrast-only are near-tied, so the empirically dominant choice varies across stochastic repetitions.
  \textbf{(c)} Parity plot comparing analytically predicted cost-to-target to realized cost of the adaptive agent (log--log). “Raw” uses the proxy prediction directly; “calibrated” rescales the prediction by a one-dimensional monotone calibration extracted from the same model family. The dashed line is the identity.
  \textbf{(d)} Robustness map reporting $p_{\mathrm{opt}}(C_0,\alpha)=\max_m p_m$, where $p_m$ is the empirical probability (over stochastic repetitions and model draws) that method $m$ achieves the lowest realized cost at that $(C_0,\alpha)$.
  \textbf{(e)} Representative slice at $\alpha \approx 0.41$ showing $p_m$ versus $C_0$, illustrating the transition from contrast-only to Imaging (both) as $C_0$ increases; OTOC and purity are rarely optimal for the parameters shown.
  \emph{(f--i) Two-regime ED benchmarks comparing full imaging to a contrast-only ablation.}
  Each column shows (top) the distribution of cost-to-discovery across disorder realizations for the three dynamical regimes (ETH, PRE, MBL; boxplots with jittered points), and (bottom) the corresponding selection share of the agent’s chosen measurement type across all steps in the run.
  \textbf{(f,g)} Camera-cheap regime: imaging readout is inexpensive, and the agent predominantly selects imaging; removing the imbalance channel (contrast-only) increases cost and increases the fraction of OTOC selections.
  \textbf{(h,i)} Camera-expensive regime: imaging readout is costlier, leading to higher overall cost and a larger relative contribution from OTOC; nevertheless imaging remains competitive and typically dominant under the parameters shown, while purity is strongly suppressed by its multi-copy cost.}
  \label{fig:s5_info_per_cost}
\end{figure*}

\paragraph*{Cost model.}
We model the dominant experimental cost as resources required to control and measure the relevant degrees of freedom per shot, separating fixed overheads from marginal readout costs. In the $(C_0,\alpha)$ decision-map analysis (Fig.~\ref{fig:s5_info_per_cost}a--e) we treat the detector as an \emph{imaging primitive} that returns both holographic contrast and a boundary-imbalance signal from $N_E$ pixels. The per-shot imaging cost is
\begin{equation}
  C_{\mathrm{img}} = C_0 + \alpha N_E,
\label{eq:S5_Cimg}
\end{equation}
where $C_0$ captures fixed overheads (state preparation, global pulses, calibration overheads) and $\alpha$ is the marginal per-pixel readout cost. We consider two imaging channels built from this primitive: (i) \emph{Imaging (both)} using joint $(\text{contrast},\text{imbalance})$ readout, and (ii) a \emph{contrast-only} ablation that discards the imbalance component while keeping the same per-shot cost $C_{\mathrm{img}}$, isolating the information benefit of the second channel.

For a representative OTOC protocol we take a bulk-scaled cost
\begin{equation}
  C_{\mathrm{OTOC}} = \kappa_{\mathrm{OTOC}} N_S,
\label{eq:S5_Cotoc}
\end{equation}
where $N_S$ is the bulk system size and $\kappa_{\mathrm{OTOC}}$ summarizes overheads associated with global control, time reversal/echo structure, and/or full-system readout. For the purity benchmark we take
\begin{equation}
  C_{\mathrm{pur}} = \kappa_{\mathrm{pur}} N_S \, n_{\mathrm{copies}},
\label{eq:S5_Cpur}
\end{equation}
reflecting multi-copy resources. These forms are not device-specific; they are designed to distinguish a \emph{camera-cheap} regime (small $\alpha$ at fixed $C_0$) from a \emph{camera-expensive} regime (large $\alpha$), while capturing the scaling contrast between boundary imaging and bulk diagnostics.

\paragraph*{Information-per-cost proxy and analytic decision map.}
Within this cost model we assign each diagnostic $m$ a proxy information-per-cost $I_m^*/C_m$. For each method, $I_m^*$ is obtained by maximizing over measurement time a closed-form proxy derived from Gaussian likelihood models for the measurement outcomes. For scalar channels (contrast-only, OTOC, purity) the proxy is a between-regime variance divided by the corresponding noise variance. For Imaging (both) it is a multivariate analogue: a quadratic form built from the between-class covariance and the inverse noise covariance for the joint $(\text{contrast},\text{imbalance})$ readout. Under the Gaussian approximation these proxies track the mutual information between the discrete regime label and the measurement outcome. Scanning over $(C_0,\alpha)$ yields the analytic “winner” map in Fig.~\ref{fig:s5_info_per_cost}a.

\paragraph*{Adaptive agent and robustness reporting.}
To test that the analytic map is not a proxy artefact, we simulate an adaptive Bayesian agent that chooses (method, measurement time) to reach a fixed classification confidence with minimal \emph{total} cost. At each step the agent updates a posterior over regimes, evaluates expected information gain of candidate measurements under the same Gaussian likelihood model, divides by per-shot cost, and executes the action that maximizes predicted information-per-cost.

Figure~\ref{fig:s5_info_per_cost}b shows the empirically dominant protocol on a coarse grid in $(C_0,\alpha)$. The mixed band indicates a low-margin region where Imaging (both) and contrast-only are near-tied, so the dominant choice varies across stochastic repetitions. We therefore report robustness probabilistically: Fig.~\ref{fig:s5_info_per_cost}d plots $p_{\mathrm{opt}}(C_0,\alpha)=\max_m p_m$, the maximum probability that any method is the lowest-realized-cost method at that point, and Fig.~\ref{fig:s5_info_per_cost}e shows a representative slice through $p_m$ at $\alpha\approx 0.41$.

\paragraph*{Predicted-versus-realized cost calibration.}
Figure~\ref{fig:s5_info_per_cost}c compares analytically predicted cost-to-target to realized cost of the adaptive agent. A systematic distortion is expected because the proxy compresses the sequential decision process into a single-step metric. We therefore show both a \emph{raw} prediction and a \emph{calibrated} prediction obtained by fitting a one-dimensional monotone map from proxy predictions to realized costs within the same model family. The calibration improves agreement while preserving ordering, so the decision boundaries in Fig.~\ref{fig:s5_info_per_cost}a remain interpretable at the proxy level while the parity plot quantifies the remaining $\mathcal{O}(1)$ mismatch.

\paragraph*{Two-regime benchmarks: full imaging vs contrast-only.}
Panels (f--i) provide a complementary view in which cost parameters are held fixed and the full sequential decision process is summarized by (i) the distribution of cost-to-discovery across disorder realizations and (ii) the selection share of the agent’s chosen measurement type across all steps. We compare a \emph{camera-cheap} regime (Fig.~\ref{fig:s5_info_per_cost}f,g) to a \emph{camera-expensive} regime (Fig.~\ref{fig:s5_info_per_cost}h,i). Within each regime we run the agent with either full imaging (contrast plus imbalance; panels f,h) or a contrast-only ablation (panels g,i), keeping all other assumptions fixed.

In the camera-cheap regime, the agent predominantly selects imaging in the full-imaging case and achieves the lowest median cost-to-discovery (panel f). Removing the imbalance channel increases cost-to-discovery and increases the fraction of OTOC selections (panel g), consistent with the loss of multivariate information at fixed imaging cost. In the camera-expensive regime, costs increase overall. In the full-imaging comparison the OTOC selection share rises from $0\%$ in panel f to $17\%$ in panel h, whereas in the contrast-only ablation it remains $27\%$ in both panels g and i; imaging nevertheless remains the dominant selected method under the parameters shown. In all cases, purity is strongly suppressed by its multi-copy cost scaling, providing a conservative benchmark for resource-intensive bulk diagnostics.

Overall, this section links the $(C_0,\alpha)$ decision maps (a--e) to fixed-parameter benchmarks (f--i) within one internally consistent model. The conclusion is conditional: within the stated stylized cost, noise and likelihood assumptions, detector-based imaging can be information-per-cost optimal when boundary readout is inexpensive relative to bulk manipulation. These simulations do not establish a universal or hardware-specific resource advantage.

\section*{S6. Connecting theory to observation: a calibrated diagnostic protocol}

\paragraph{Objective.}
The operational phase-imaging channel is defined from the reference-nulled detector movie rather than from the detector's uncoupled spatial texture. The workflow is: (i) obtain the isolated-detector $g=0$ reference, (ii) establish the weak-coupling window by the $g^2$ collapse of $\delta\mathcal C(t;g)$, (iii) fix an operating coupling inside that tested window, and (iv) extract phase-sensitive summaries from $\Delta m_i(t)$ and $\delta\mathcal C(t)/g^2$. The entanglement statement is logically separate, concerns the $S|E$ interface rather than internal bulk cuts, and follows from detector retention under the assumptions of Theorem~\ref{thm:holo-compact-SI}.

\paragraph{Detector-level phase summaries.}
The calibrated movie is compressed into a small set of predefined summaries: an early-time ETH-like decay time, the mean and late-time reference-nulled response, finite-window spectral descriptors, site-resolved persistence, and--when spatial images are compared directly--the pairwise map distance $D_{\theta\theta'}(t)$. No universal equality between time-domain and spectral exponents is assumed. Snapshot Z-scoring is used only for visual morphology; quantitative distances are evaluated before Z-scoring.

\paragraph{Statistical interpretation.}
The disorder-resolved results support a reproducible median hierarchy across the finite-size benchmark ensembles, not perfect classification of every realization. Global Kruskal--Wallis tests reported in Supplementary Fig.~\ref{fig:supp_phase_stats} establish evidence for regime dependence of the selected scalar summaries. No claim of significance for every regime pair is made from the global test alone. Likewise, the map distances in main-text Fig.~3 quantify distances between ensemble-mean images and should not be interpreted as single-shot classification accuracy.

\paragraph{Entanglement certificate.}
Independently of the phase call, each detector run supplies the reference-state retention statistic $R_E(t)$. Under the pure-product and unitary-evolution assumptions of Theorem~\ref{thm:holo-compact-SI},
\[
S_2(t)\le -2\log R_E(t),
\]
or, with finite shots, $S_2(t)\le-2\log R_{\rm lo}(t)$ at the chosen confidence level. Thus calibrated imaging and entanglement certification remain separate operational channels: the former characterizes dynamical-regime fingerprints, whereas the latter provides a rigorous upper ceiling on system--detector R\'enyi-2 entanglement.

\bibliographystyle{apsrev4-2}
\bibliography{refnew}

\end{document}